\documentclass[a4paper,onecolumn,11pt]{quantumarticle}
\pdfoutput=1
\usepackage[utf8]{inputenc}
\usepackage[english]{babel}
\usepackage[T1]{fontenc}
\usepackage{amsmath}
\usepackage{natbib}
\setcitestyle{numbers,comma,square}
\usepackage{hyperref}
\usepackage{enumitem}
\usepackage{colortbl}
\usepackage{tabularx}
\usepackage{etoolbox}
\usepackage{tcolorbox}
\usepackage{tikz}
\usepackage{lipsum}
\allowdisplaybreaks
\usepackage{mathtools}
\usepackage{amsmath,amsfonts,amssymb,amsthm,calc}
\usepackage{commath}
\usepackage{physics}
\usepackage[T1]{fontenc}

\newtheorem{theorem}{Theorem}
\newtheorem{lemma}{Lemma}

\newtheorem{defn}{Definition}
\newtheorem{protocol}{Protocol}

\newtheoremstyle{theorem}{4mm}{1mm}{\itshape}{ }{\bfseries}{.}{ }{}

\usepackage{thmtools, thm-restate}

\newenvironment{proofof}[1]{\begin{trivlist}\item[]{\flushleft\bf 
Proof of~#1 }}
{\qed\end{trivlist}\nopagebreak}

\begin{document}
\title{Towards Units of Multipartite Nonlocality}

\author{Hafiza Rumlah Amer$^1$, Amin Shiraz Gilani$^2$, Peter H\o yer$^3$, and Jibran Rashid$^4$}

\affil{$^{1,4}$School of Mathematics and Computer Science, Institute of Business Administration, Karachi, Pakistan\\
$^2$ QuICS, University of Maryland, United States of America\\
$^3$ Department of Computer Science, University of Calgary, Canada}

\email{hramer@iba.edu.pk, asgilani@umd.edu, hoyer@ucalgary.ca, jrashid@iba.edu.pk} 
\maketitle
\begin{abstract}
Characterizing the strength of multipartite nonlocal correlations requires distinguishing between different types of multipartite nonlocality. One approach is to find the best protocol that simulates a nonlocal correlation and then quantify the resource used by the protocol. We construct a provably optimal nonadaptive protocol to simulate an $n$-partite \textsf{THRESHOLD} box by $n$ spatially separated players who share boxes that are at most $(n-1)$-partite. Intuitively, the \textsf{AND} function with threshold $t=n$ is the easiest to simulate, while \textsf{MAJORITY} with $t=n/2$ is the hardest. However, we find that the simulation error peaks at threshold $t=(2-\sqrt{2})\,n \approx 0.586\,n$,  where $\epsilon$ approaches $3-2\sqrt{2} \approx 0.172$. This suggests a possible application in the search for principles that bound quantum nonlocality via trivial communication complexity by using $t=(2-\sqrt{2})\,n$ rather than $n/2$. Finally, the limited set of boxes used in our protocol may serve as a stepping stone towards identifying a universal gate set to simulate multipartite nonlocality.
\end{abstract}
\section{Introduction}
Nature presents us with a wonderful dilemma in the form of stronger than quantum no-signalling correlations manifested in the form of Popescu Rohrlich~(\textsf{PR}) boxes~\cite{Popescu94b}. On one hand we have to come to terms with how quantum physics manifests stronger than \emph{classical} correlations~\cite{bell64} by considering the interplay between notions such as realism and locality~\cite{EPR35}. At the same time, our ability to utilize such correlations for non-trivial information processing protocols~\cite{Dam05} is restricted by the limits placed on the strength of these correlations by quantum physics~\cite{Tsirel80}. How does nature handle the task of identifying where to draw the boundary?

Recent work on genuine multipartite nonlocality considers network based definitions~\cite{Sup2020, CT2021, Sup2022, Tav2022, PGT2022} rather than Svetlichny's bilocal framework~\cite{Curchod15}. An~$n$-partite correlation is genuinely multipartite nonlocal if it cannot be obtained from shared randomness together with any composition of causal resources shared by at most $n-1$ players~\cite{EWolf,EWolf1}. The set of correlations attainable without $n$-partite causal resource coincides with the one characterized by the no-signalling and independence principles of Gisin~\emph{et al.}~\cite{Gisin2020}. For networks of bipartite no-signaling boxes, Bierhorst~\cite{Bierhorst2021} showed that quantum mechanics predicts tripartite correlations that no such network reproduces. Mao~\emph{et al.}~\cite{Test_22} derived an inequality with the inflation technique that only bipartite networks satisfy and GHZ measurements violate. Bierhorst~\cite{Bierhorst2024} gave a rigorous foundation for wired no-signalling resource networks, proving that the induced joint distribution is well defined and no-signalling. Bierhorst and Prakash~\cite{Bierhorst2023} studied the hierarchy of these notions along with the role of entangled measurements. These works ask whether a correlation can be produced with resources of limited size. Our work pursues a related direction of inquiry. How well can we simulate an $n$-partite \textsf{THRESHOLD} box using $(n-1)$-partite boxes in Svetlichny's framework?

Forster and Wolf~\cite{Forster11a} establish the \textsf{PR} box as an asymptotic unit of bipartite nonlocality by showing that the statistics of any bipartite correlation can be simulated to arbitrary accuracy using a finite number of \textsf{PR} boxes. However, for multipartite nonlocal correlations they show that nonadaptive protocols using \textsf{PR} boxes are limited to a constant accuracy while adaptive protocols are lower bounded by error $\Omega(1/m)$ where $m$ represents number of bipartite boxes accessible to each player. Towards the goal of identifying multipartite units of nonlocality, we ask the question of how well the $n$ players can simulate an $n$-partite correlation while utilizing at most $(n-1)$-partite nonlocal boxes. We simulate a bounded error box where the bound on the errors over all inputs is minimized rather than independently considering the error for each input. %Note that a uniform error box is also a bounded error box.

\section{Results}
We provide two optimal bounds on simulation of $n$-partite \textsf{THRESHOLD} nonlocal boxes by $n$ spatially separated players in Svetlichny nonlocal model. The resources available to players are aligned with the Svetlichny framework that is, they have access to at most $(n-1)$-partite nonlocal boxes. The results are based on the bilocal structure of the correlation generated by $n$ players. We distinguish between the following two error models.
\begin{itemize}
    \item Error in simulating a conditional distribution of a given nonlocal box.
    \item Error in simulating the value achieved on a Bell inequality for a given nonlocal box.
\end{itemize} 
We consider the tripartite \textsf{PR} box in the Preliminaries Section~\ref{prelim} as an example to distinguish between the two models. Our analysis focuses on the correlations generated by the threshold function, i.e., the $n$ players need to simulate the probability distribution of the \textsf{THRESHOLD} box. The key contribution is the optimal nonadaptive protocol~\hyperref[prot1]{$\mathcal{P}_1$} for this simulation using a limited set of gates. The bounded error $\epsilon$ achieved by protocol~\hyperref[prot1]{$\mathcal{P}_1$} serves as a limit on the simulation.

\begin{restatable}{theorem}{thmone}
\label{thm1}
    \hyperref[prot1]{$\mathcal{P}_1$} is the optimal nonadaptive protocol to simulate the probability distribution of an $n$-partite \textsf{THRESHOLD} box for $(n-1,1)$ bipartition of $n$ players.  
\end{restatable}
Note that the bounded error $\epsilon$ achieved by protocol \hyperref[prot1]{$\mathcal{P}_1$} is not optimal for any arbitrary bipartition $(n-k,k)$ of the players where $k \neq 1$. As a counterexample, we provide a protocol \hyperref[prot2]{$\mathcal{P}_2$} that attains a simulation error lower than $\epsilon$ in Lemma~\ref{counter_eg}. A second contribution of our paper is the optimal bound on the value of $n$-partite \textsf{THRESHOLD} box in the Svetlichny framework.
\begin{restatable}{theorem}{thmtwo}
\label{thm_val}
   The optimal simulation value $V^*$ of an $n$-partite \textsf{THRESHOLD} box for bipartition $(n-1,1)$ is also optimal over all possible bipartitions of the $n$ players. The value is given by
    \begin{equation*}\label{max_sim_val}
        V^*=1-\delta,
    \end{equation*}
    where the simulation error of the value is $\delta=\frac{1}{2^{n-1}} \binom{n-1}{t-1}$ and $t$ is the correlation threshold.
\end{restatable}

Unlike Theorem~\ref{thm1}, the optimal bound on simulation value holds for all bipartitions $(n-k,k)$. This raises the natural question whether the bound is optimal for the entire class of \textsf{XOR} nonlocal boxes. We provide a counter example in Lemma~\ref{counter_eg2} that identifies a better strategy in the case $n=4$. We show that a $(2,2)$ bipartition for non-threshold \textsf{XOR} boxes can achieve a higher value than the one achieved by $(3,1)$.

Our protocols \hyperref[prot1]{$\mathcal{P}_1$} and \hyperref[prot2]{$\mathcal{P}_2$} use a special class of nonlocal boxes that we call \textit{bandwidth boxes} (Equation~\ref{bandwidth_defn}). Given the important role they play in the simulations, further investigation is needed to identify their possible role in a universal gate set for multipartite nonlocality. 

\section{Preliminaries}\label{prelim}
 Svetlicnhy~\cite{GSvet2} defined a \textit{genuinely $n$-partite nonlocal distribution} by introducing the following bilocal framework.
\begin{defn}
    A general bipartition of the probability distribution $p$ for $n$ players in Svetlichny's framework is given by
\begin{equation}\label{svet(n-k,k)}
p(a_1 \ldots a_n |x_1 \ldots x_n)= \sum_{\lambda, I, J} q_{\lambda} p_{\lambda}(a_I | x_I)p_{\lambda}(a_J | x_J)
\end{equation}
where $\sum_{\lambda}q_\lambda=1$ and $p(a_1 \ldots a_n |x_1 \ldots x_n)$ represents the probability of producing outputs $a_1, \ldots, a_n$ for inputs $x_1, \ldots, x_n$. Here $I$ and $J$ are two disjoint sets of the spatially separated players such that $|I|+|J|=n.$ 
\end{defn}

Equation~\ref{svet(n-k,k)} expresses the probability distribution as a convex combination of all possible bipartitions of the $n$ players. Let $|I|=n-k$ and $|J|=k$ where $1 \leq k \leq n-1$. The players in group $I$ share at most $(n-k)$-partite nonlocal boxes and players in group $J$ may share at most $k$-partite nonlocal boxes. The summation over $I$ and $J$ in Equation~\ref{svet(n-k,k)} allows the players to share at most $(n-1)$-partite nonlocal boxes with probability distribution $q_\lambda$. When $k=1,$ the probability reduces to the distribution
\begin{equation*}\label{svet(n-1,1)}
    p(a_1 \ldots a_n |x_1 \ldots x_n)= \sum_{i=1}^n \sum_{\lambda_i}q_{\lambda_i} p_{\lambda_i}(a_i|x_i)p_{\lambda_i}(a_1 \ldots a_{i-1} a_{i+1} \ldots a_n |x_1 \ldots x_{i-1} x_{i+1} \ldots x_n ).
\end{equation*}
Any distribution $p(a_1 \ldots a_n |x_1 \ldots x_n)$ that can not be decomposed into the form of Equation~\ref{svet(n-k,k)} is called \textit{genuinely $n$-partite nonlocal}. We fix the $(n-1,1)$ bipartition and simulate the distribution of of an $n$-partite \textsf{THRESHOLD} box which is a symmetric \textsf{XOR} box.
\begin{defn}\label{XOR_defn}
Let $f: \{0,1\}^n \to \{0,1\}$ be a Boolean function. The $n$-partite \textsf{XOR} box of $f$ is the no-signalling  box shared by $n$ players in which player receives an input bit $x_i \in \{0,1\}$ and produces an output bit $a_i \in \{0,1\}$ such that
\begin{equation*}
f(x_1,x_2, \ldots, x_n)=\bigoplus_{i=1}^n a_i. 
\end{equation*}
\end{defn}

\textsf{XOR} boxes are no-signalling resources and they are sufficient for every task that depends only on the parity of the outputs. The parity statistics of any box, even that signals, is a convex combination of deterministic parity functions of the inputs. Each such function is realized by exactly a no-signalling \textsf{XOR} box and a convex combination of these boxes using shared randomness, reproduces the same parity statistics~\cite{Curchod15}. The same holds when players are divided into groups according to a general bipartition $(n-k,k)$. The groups are independent given the shared randomness, and the total parity is the XOR of output parities of the groups. Thus, the signalling inside each group can be replaced by no-signalling boxes~\cite{Curchod15}. Both the bounded error and the value considered in this paper depend only on the output parity. We therefore restrict the optimization over no-signalling \textsf{XOR} boxes only.

If $f(x)$ only depends on the Hamming weight $|x|$ of the input bit strings, the box is called a symmetric \textsf{XOR} box. An $n$-partite \textsf{THRESHOLD} box is a symmetric \textsf{XOR} box defined as follows.
\begin{defn}\label{thr_box}
An $n$-partite \textsf{THRESHOLD} box is a symmetric \textsf{XOR} nonlocal box that outputs $a_{|x|}=a_1 \oplus a_2 \oplus \cdots \oplus a_n =  f_t(x)$ on input string $x \in \{0,1\}^n$, where the output threshold function $f_t(x)$ is given by 
\begin{equation}\label{thr_fn}
    f_{t}=\begin{cases}
    1 & |x| \geq t\\
    0 & \text{otherwise}
\end{cases}
\end{equation}
and $0 \leq t \leq n$. 
\end{defn}

Note that it is sufficient to consider $\frac{n}{2} \leq t \leq n$ due to symmetry. When $t=n$, the \textsf{THRESHOLD} box corresponds to the $n$-partite \textsf{PR} box. The value $V$ of a box for a given threshold $t$ is determined by
\begin{equation}\label{value}
V= \frac{1}{2^n}\sum_{x \in \{0,1\}^n} (-1)^{f_t(x)} \prod_{i=1}^n \hat{a}_{x_i},
\end{equation}
where $\hat{a}_{x_i} \in \{+1,-1\}$ is the output mapping $\hat{a}_{x_i} = (-1)^{a_{x_i}}$. Next we define the bounded error $\epsilon$ on the probability distribution of an $n$-partite \textsf{THRESHOLD} box.
\begin{defn}\label{ep_defn}
Let $N_t$ be the perfect \textsf{THRESHOLD} box represented by an $(n+1)\times 2$ matrix whose row $h$ gives output parity distribution on input of Hamming weight $h$ and columns $p$ represent the output parity. Let $Noise_t$ be the noise matrix with entries $noise_{h,p}=(-1)^{n_{h,p}}$ where $n_{h,p}$ are the entries of $N_t$. An erroneous box $N_t^e$ outputs an incorrect parity on inputs of weight $h$ with probability $\delta_h$ decomposed as
\begin{equation*}
    N_{h,p}^e=n_{h,p} + \delta_h noise_{h,p}
\end{equation*}
for all $h$ and $p$. The bounded error for the erroneous box $N_t^e$ is given by
\begin{equation}\label{ep_defn_eq}
        \epsilon=\max_{h} \{\delta_h\},
\end{equation}
If row errors $\delta_h$ are equal for all $h$ then the bounded error is uniform such that $\epsilon=\delta_h$ and $N_t^e=N_t+\epsilon Noise_t.$  
\end{defn}

To better illustrate our framework, let us consider a tripartite \textsf{PR} box simulated by Alice, Bob and Charlie. They receive input bits $\{x,y,z\}$ and output bits $\{a,b,c\}$ respectively. Communication is not allowed between the players after receiving their inputs. The conditional probability distribution $p(abc|xyx)$ generated by the players is said to be \emph{genuinely tripartite nonlocal}~\cite{GSvet} in the Svetlichny model, if it doesn't admit the decomposition
\begin{equation*} \label{svet3}
    p(abc|xyx)= \sum_{\lambda} q_{\lambda} p(a|x)p(bc|yz) + \sum_{\mu} q_{\mu} p(b|y)p(ac|xz)
    +\sum_{\nu} q_{\nu} p(c|z)p(ab|xy),
\end{equation*} 
where $\sum_\lambda q_\lambda+\sum_\mu q_\mu+\sum_\nu q_\nu=1$. The distribution is a convex combination of the three possible bipartition of the players. The players within a grouping are allowed any arbitrary bipartite resource to generate their part of the distribution.
\begin{figure}[t]
\centering
\centering\captionsetup{width=\linewidth}
    \includegraphics[width=6cm, height=4.5cm]{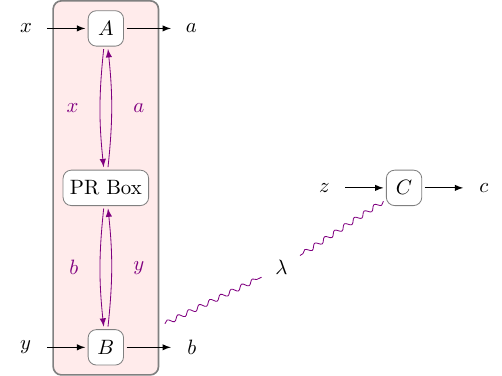}
    \caption{\textsf{PR} box shared between players Alice and Bob. Charlie is completely local. All players have access to shared randomness $\lambda$ with each other.}
    \label{svet_PR}
\end{figure}
\begin{itemize}
    \item \textit{\textbf{Simulation of Value.} } Alice, Bob and Charlie simulate the value of a tripartite \textsf{PR} box such that Alice and Bob utilize a bipartite \textsf{PR} box to produce their output bits and Charlie outputs locally as shown in Figure~\ref{svet_PR}. The optimal value of the simulated tripartite \textsf{PR} box is no more than the optimal classical value $V^*=0.75$, where  
%{\small
\begin{equation*}
 V=\frac{1}{8}\left( \sum_{x,y,z}\langle a_xb_yc_z\rangle-2\langle a_1b_1c_1\rangle \right)
\end{equation*} 
%}
and the corresponding winning probability is $p^*=(V^*+1)/2=7/8 = 0.875.$ The matrix representation of the players strategy in terms of the  erroneous tripartite box $N^e_3$ in Definition \ref{ep_defn} is given by
\begin{equation*}\label{simValue}
    \bordermatrix{
& 0 & 1 \cr
0 & 1 & 0 \cr
1 & 1 & 0 \cr
2 & \frac{2}{3} & \frac{1}{3} \cr
3 & 0 & 1 
 }= \bordermatrix{
        & 0 & 1 \cr
       0 & 1 & 0 \cr
       1 & 1 & 0 \cr
       2 & 1 & 0 \cr
       3 & 0 & 1 
        } + \bordermatrix{
        & 0 & 1 \cr
        0 &-\delta_0 & \delta_0 \cr
        1 &-\delta_1 & \delta_1 \cr
        2 &-\delta_2 & \delta_2 \cr
        3 &\delta_3 & -\delta_3  
    }.
\end{equation*}
Here, the column labels of the matrices represent the output parity and row labels represent the Hammming weight of the input bit string for the corresponding box. This strategy achieves bounded error  $\epsilon=\frac{1}{3}\approx 0.333$. Next we show that the players can achieve a bounded error less than $1/3$ by simulating the probability distribution of the tripartite \textsf{PR} box. This requires that they use local permutations of the bipartite \textsf{PR} box.
\item \textit{\textbf{Simulation of Distribution.} }The players task is to minimize the error $\epsilon$ by utilizing bipartite resources with probabilities $p_i's$ such that
\begin{equation}\label{obj_3}
\sum_i p_i B_{h,p}^i -\delta_h noise_{h,p} = n_{h,p},
\end{equation}
where $n_{h,p}$ are the entries of the tripartite \textsf{PR} box $N_3$, $noise_{h,p}$ are entries of the perfect noise box $Noise_3$ and $B_{h,p}^i$ are entries of $B_i$. Here $B_i$ is a matrix representation of the combined strategy of the three players where Alice and Bob use a bipartite \textsf{PR} box, while Charlie outputs locally. It is sufficient for Alice and Bob just share a \textsf{PR} box since all nonlocal vertices of the bipartite no-signalling polytope with binary inputs and outputs are local permutations of the \textsf{PR} box. Following is the optimal strategy for three players to simulate the distribution of a perfect tripartite \textsf{PR} box.
\begin{enumerate}[label=\arabic*.]
    \item All players output $0$ with probability $p_1=\frac{3}{16}$.
    \item Alice and Bob utilize a \textsf{PR} box to produce their outputs while Charlie always outputs $0$ with probability $p_2=\frac{9}{16}.$
    \item With probability $p_3=\frac{3}{16}$ Charlie outputs his input bit while Alice and Bob use the following \textsf{PR} box permutation
    \begin{equation*}
    p_{ab|xy}=\begin{cases}
        \frac{1}{2} & \text{if } a \oplus b = 1 \oplus xy \textrm{ and} \\
        0 & \text{otherwise.}  
    \end{cases}
    \end{equation*}
    \item Charlie outputs his input bit with probability $p_4=\frac{1}{16}$ while Alice and Bob use the following local box
    \begin{equation*}
    p_{ab|xy}=\begin{cases}
        \frac{1}{2} & \text{if } a \oplus b = x\oplus y \textrm{ and}\\
        0 & \text{otherwise.}  
    \end{cases}
    \end{equation*}
\end{enumerate}
\begin{table}[t]
    \centering
    \begin{tabular}{c|c}
       Simulation of Distribution   &  Simulation of Value \\
         \hline \\
        $\epsilon^*= 0.1875$ &  $\epsilon =1/3$\\
        $p=0.8125$ & $p^*=0.875$\\
        $V=0.625$ &
        $V^*=0.75$
    \end{tabular}
    \caption{Table compares the minimum bounded error $\epsilon^*$ on the distribution and the maximum value $V^*$ of the tripartite \textsf{PR} box in Svetlichny framework.The probability distribution with the optimal bounded error does not have the optimal value of the box and vice versa.}
    \label{sim_vs_dist}
\end{table}
Combining these strategies in the form of Equation~\ref{obj_3} gives the decomposition
\begin{equation*}\label{optimal_tri}
    \frac{3}{16}\begin{pmatrix}
        1 & 0 \\
        1 & 0 \\
        1 & 0 \\
        1 & 0 \\ 
    \end{pmatrix}+ \frac{9}{16}\begin{pmatrix}
        1 & 0 \\
        1 & 0 \\
        \frac{2}{3}& \frac{1}{3} \\
        0 & 1 \\ 
    \end{pmatrix}+\frac{3}{16}\begin{pmatrix}
        0 & 1 \\
        \frac{1}{3} & \frac{2}{3} \\
        1 & 0 \\
        0 & 1 \\ 
    \end{pmatrix}+\frac{1}{16}\begin{pmatrix}
        1 & 0 \\
        0 & 1 \\
        1 & 0 \\
        0 & 1 \\ 
    \end{pmatrix}+\begin{pmatrix}
        \delta_0 & -\delta_0 \\
        \delta_1 & -\delta_1 \\
        \delta_2 & -\delta_2 \\
        -\delta_3 & \delta_3 \\ 
    \end{pmatrix} = \begin{pmatrix}
        1 & 0 \\
        1 & 0 \\
        1 & 0 \\
        0 & 1 
        \end{pmatrix},
\end{equation*}
where the RHS is the perfect tripartite \textsf{PR} box. Solving the equation gives the optimal bounded uniform error $\epsilon^*=\delta_0=\delta_1=\delta_2=\delta_3=\frac{3}{16} = 0.1875$. The corresponding winning probability of the simulated tripartite box is computed as 
\begin{align*}
 p&=\frac{1}{2^3}\sum_{h=0}^3 \binom{3}{h} (1-\delta_h)  \\
 &=1-\epsilon^*=\frac{13}{16} = 0.8125.
\end{align*}
Similarly, the corresponding value is $V=2p-1=5/8 = 0.625$. The optimal bounded error $\epsilon^*$ is less than $\epsilon=1/3$, but the  the corresponding value and the success probability are lower than those obtained by simulating the value of the tripartite \textsf{PR} box i.e. $V < V^*$ and $p < p^*$ as shown in Table~\ref{sim_vs_dist}. We build on this example in the next Section to give the optimal protocol for an $(n-1,1)$-bipartition simulation of the distribution of an $n$-partite \textsf{THRESHOLD} box.
\end{itemize}

\section{Nonadaptive Simulation Protocols}
We start by describing a protocol for simulating \textsf{XOR} boxes by $n$ spatially separated players with shared randomness that establishes a baseline for the error.

\begin{lemma}\label{XOR_gen}
  Any \textsf{XOR} box can be simulated with bounded error $\epsilon \leq 1/4$ in bipartition $(n-1,1)$ where $n-1$ players use an $(n-1)$-partite \textsf{XOR} box.
\end{lemma}
\begin{proofof}{Lemma~\ref{XOR_gen}} One player is chosen at random with uniform distribution and all the remaining $n-1$ players form a group. Let $x \in \{0,1\}^{n-1}$ and $y \in \{0,1\}$ be the input bits to the group of $n-1$ players and the first player respectively. Let $f(x,y)$ be the output parity of the $n$-partite \textsf{XOR} box. Let $g(x)$ be the output of the group with $n-1$ players and $h(y)$ be the output of the first player. The output parity of the players is $g(x) \oplus h(y)$.

Consider the following simple protocol which uses two shared uniform and independent random bits $a$ and $b$.  For a fixed $a$, $f(\cdot,a)$ represents the $(n-1)$-partite \textsf{XOR} box obtained from $f$ by replacing the last input bit by $a$. The players fix their strategy to $g(x)=f(x,a)$ and $h(y)=(a \oplus y)\wedge b$. Using this strategy, exactly one of the four pairs of random bits $a$ and $b$ produces an erroneous output on every input. When $a=y,$ the group outputs $g(x)=f(x,y),$ the first player outputs $h(y)=0$ and the output parity of the $n$ players is $g(x) \oplus h(y)=f(x,y)$ which is correct for both choices of $b$. When $a=y\oplus 1,$ the group outputs $g(x)=f(x,y\oplus 1 )$ and the first player outputs $h(y)=b$, thus the output parity of the $n$ players $g(x) \oplus h(y)=f(x,y \oplus 1)\oplus b$ is equal to $f(x,y)$ only when $b=f(x,y)\oplus f(x,y\oplus 1).$ For $a=y$, both values of $b$ are correct and for $a=y \oplus 1$, exactly one of the values of $b$ is correct. Hence, $3$ of the possible $4$ pairs of $(a,b)$ are correct on every input and the error is exactly $1/4$ for every $n$-partite \textsf{XOR} box.
\end{proofof}

In general, there exists four possibilities for the shared  random bits $(a,b)$ for any \textsf{XOR} box. Fixing the values of the bits $a$ and $b$ fixes the corresponding strategy $S_{a,b}$ of the $n$ players. When $n$-partite \textsf{THRESHOLD} box is simulated by the $n$ players in $(n-1,1)$ bipartition, each strategy $S_{a,b}$ is deterministic for a fixed pair $(a,b)$. If $a=0$, then $g(x)=f(x,0)$ corresponds to the $(n-1)$-partite \textsf{THRESHOLD} box with threshold $t$ and if $a=1$, then $g(x)=f(x,1)$ corresponds to the $(n-1)$-partite \textsf{THRESHOLD} box with threshold $t-1.$  If $b=0$ then the output of the first player will always be $0$ but if $b=1$, then the first player outputs $h(y)=a \oplus y.$ The strategies $S_{a,b}$ for $n$-partite \textsf{THRESHOLD} box are listed below.
\begin{enumerate}
    \item {$\mathbf{S_{0,0}:}$} The group shares an $(n-1)$-partite \textsf{THRESHOLD} box with threshold $t$ and the first player always outputs $0$. There are exactly $\binom{n-1}{t-1}$  erroneous input bit string corresponding to $y=1$ and $|x|=t-1$.
    \item {$\mathbf{S_{0,1}:}$} The group shares an $(n-1)$-partite \textsf{THRESHOLD} box with threshold $t$ and the first player always outputs its input bit. There are exactly $2^{n-1}-\binom{n-1}{t-1}$  erroneous input bit strings corresponding to $y=1$ and $|x|\neq t-1$. 
    \item {$\mathbf{S_{1,0}:}$} The group shares an $(n-1)$-partite \textsf{THRESHOLD} box with threshold $t-1$ and the first player always outputs $0$. There are exactly $\binom{n-1}{t-1}$  erroneous input bit strings corresponding to $y=0$ and $|x|=t-1$.
    \item {$\mathbf{S_{1,1}:}$} The group shares an $(n-1)$-partite \textsf{THRESHOLD} box with threshold $t-1$ and the first player always outputs  negation of its input bit. There are exactly $2^{n-1}-\binom{n-1}{t-1}$  erroneous input bit strings corresponding to $y=0$ and $|x|\neq t-1$.
\end{enumerate}
\begin{comment}
    The output parity $g(x) \oplus h(y)$ of the $n$ players is correct if 
\begin{itemize}
    \item $h(y)=0$ and $g(x)=\begin{cases}
        1 & \text{if } |x| \geq t\\
        0 & \text{if } |x| < t
    \end{cases}$
    \item $h(y)=1$ and $g(x)=\begin{cases}
        1 & \text{if } |x| \geq t-1\\
        0 & \text{if } |x| < t-1
    \end{cases}$
\end{itemize}
\end{comment}
The strategy $S_{0,1}$ is correct when $y=0$ for every $|x|$ and gives erroneous outputs whenever $y=1$ for every $|x|$. Similarly, strategy $S_{1,1}$ is correct when $y=1$ for every $|x|$ and gives erroneous outputs whenever $y=0$. The error is lopsided in both strategies. In order to evenly distributed the error over the group's input bit strings $x$, we define a family of $(n-1)$-partite nonlocal local boxes called \textit{bandwidth boxes} $B_k$. Bandwidth boxes interpolate between the strategies $S_{0,1}$ and $S_{1,1}.$
\begin{defn}
    An $(n-1)$-partite \textit{bandwidth} box $\mathcal{B}_k$ is a no-signaling box that outputs $a_{|x|}$ for input string $x \in \{0,1\}^{n-1}$ as follows
    \begin{equation}\label{bandwidth_defn}
    a_{|x|}=\begin{cases}
        0 & \text{if } (0 \leq |x| \leq k-1 ) \lor ( |x| = t-1) \lor (\max\{n-k,t\} \leq |x| \leq n-1) \\
        1 & \text{otherwise,}
    \end{cases}
    \end{equation}
     where $t$ is the threshold such that $\frac{n}{2} \leq t \leq n$ and $0\leq k \leq n-2$.
\end{defn}
     \begin{table}[t]
            \centering
            \begin{tabular}{c|c|c|c|c|c|c}
               $|x|$  & $a_{|x|}$ &  $f(x,0)$ & $f(x,1)$ & $a_{|x|} \oplus 0$ & $a_{|x|} \oplus 1$ & $f(x,y)=a_{|x|} \oplus y$ \\
               \hline 
                 $\{0,\ldots,k-1\}$ & $0$ & $0$ & $0$ & $0$ & $1$ & $y=0$\\
                 $\{k,\ldots,t-2\}$ & $1$ & $0$ & $0$ & $1$ & $0$ & $y=1$\\ 
                $t-1$& $0$ & $0$ & $1$ & $0$ & $1$ & $y=0$ and $y=1$\\
                $\{t,\ldots,n-k-1\}$ & $1$ & $1$ & $1$ & $1$ & $0$ & $y=0$\\ 
                $\{m,\ldots,n-1\}$ & $0$ & $1$ & $1$ & $0$ & $1$ & $y=1$
            \end{tabular}
            \caption{Here, $m=\max\{n-k,t\}$. As $k$ varies from $0$ to $n-1$, the errors from each strategy fall on different inputs. The output parity of each $B_k$ is incorrect for exactly one value of $y$ except when $a_{|x|}=t-1$, hence each $B_k$ has $2^{n-1}-\binom{n-1}{t-1}$ erroneous inputs. The range $t \leq |x| \leq n-k-1$ is empty when $n-t \leq k.$}
            \label{tab_bandwidth}
        \end{table}
The bandwidth boxes $B_k$ switch the values of $y$ at $|x|=k$ and again at $|x|=n-k$ for which the output is correct and fixes $a_{t-1}=0$ which is correct for both values of $y$  as depicted in the Table~\ref{tab_bandwidth}.

%\subsection{Protocol \hyperref[prot1]{$\mathcal{P}_1$} for \textsf{THRESHOLD} Boxes}\label{subsec_thr}
\subsection{Protocol  \texorpdfstring{\hyperref[prot1]{$\mathcal{P}_1$}}{P1} for \textsf{THRESHOLD} Boxes}\label{subsec_thr}
The protocol is based on the sequence $s_j$ where $s_0=0$ and for $1 \leq j \leq n-1$ we have the form
\begin{equation}\label{rec_rel}
    s_j=(n-1)\sum_{k=0}^{j-1}\frac{j!}{k!}\frac{(n-j-1)!}{(n-k-1)!}.
\end{equation}
which can also be described by the recurrence relation $s_{j}=\frac{j}{n-j}(s_{j-1} +n -1).$
The variable $\mu_t$ classifies the threshold $\frac{n}{2} \leq t \leq n$ into three categories defined as follows
\begin{align*}
    \mu_t=\begin{cases}
        t-2 & \text{if } s_{n-t} \leq n-1, \\
        n-t-1 & \text{if } s_{n-t} > n-1 \textrm{ and}\\
        \mu_{t+1} & \text{if } t=\frac{n}{2}.
    \end{cases}
\end{align*}
We now have all the ingredients to describe the protocol \hyperref[prot1]{$\mathcal{P}_1$}.
\begin{protocol}[$\mathcal{P}_1$]\label{prot1}
One player is chosen at random with uniform distribution and all the remaining $n-1$ players form a group $A$ such that they have access to at most $(n-1)$-partite no-signaling boxes. The players use the following $\mu_t+3$ strategies. 
\begin{enumerate}
    \item The first player always outputs $0$. The remaining players use an $(n-1)$-partite \textsf{THRESHOLD} box with threshold $t$ to produce their output bits. The combined strategy of the players is represented by $T_0$ utilized with probability $q_0.$ Note that strategy $T_0$ is the same as $S_{0,0}.$
    \item The first player always outputs $0$. The remaining players use an $(n-1)$-partite \textsf{THRESHOLD} box with threshold $t-1$ to produce their output bits. The combined strategy of the players is represented by $T_1$ utilized with probability $q_1.$ Note that strategy $T_1$ is the same as $S_{1,0}.$
    \item The first player outputs the input bit. Rest of the players share an $(n-1)$-partite bandwidth box $\mathcal{B}_k$ (\ref{bandwidth_defn}) for $k \in \{0,1,\ldots,\mu_t\}.$ The combined strategy of the players is represented by $B_k$ utilized with probability $p_k.$
\end{enumerate}
\end{protocol}
The probability distributions $q_0$, $q_1$ and $p_k$ over the strategies have the following form
\begin{equation}\label{distn}
    q_0=\frac{w_{0,t}}{D}, \quad
    q_1=\frac{w_{1,t}}{D}, \quad
    p_0=\frac{v_{0,t}}{D}, \textrm{ and }
    p_k=\frac{s_{k}-s_{k-1}}{D}, \text{ with } 1 \leq k \leq \mu_t 
\end{equation}
where 
\begin{equation*}
v_{0,t}=s_{\mu_t}+n-1, \quad 
w_{0,t}=\alpha_t v_0, \quad
w_{1,t}=\gamma_t v_0 \textrm{ and } D=w_{0,t}+w_{1,t}+v_{0,t}+s_{\mu_t}.     
\end{equation*}
The terms $\gamma_t$ and $\alpha_t$ are given by the  conditions
\begin{equation}\label{alpha_gamma}
    \gamma_t=\begin{cases}
        \alpha_{t+1} & \text{if } t=\frac{n}{2}\\
        \frac{n}{n-t+1} & \text{otherwise}
    \end{cases} \quad \text{and} \quad
    \alpha_t=\begin{cases}
        2 &  \text{if } t=\frac{n}{2}\\
        \frac{s_{n-t}}{s_{\mu_t} + n-1}+1 & \text{if } s_{n-t} \leq n-1\\ 
        \frac{n}{t} & \text{if }  s_{n-t} >n-1. 
    \end{cases}
\end{equation}
\begin{lemma}\label{correctness}
    \hyperref[prot1]{$\mathcal{P}_1$} is a valid protocol.
\end{lemma}
\begin{proofof}{Lemma~\ref{correctness}}
    The correctness of the protocol \hyperref[prot1]{$\mathcal{P}_1$} is proved by showing that the probability distribution over the strategies  satisfies the non-negativity and normalization conditions. 
    \begin{enumerate}
        \item  \textit{Non-negativity.} Since the closed sum $s_j$ (\ref{rec_rel}) is always nonnegative and $s_{j+1} > s_j$ for all $j$, the variables $v_{0,t}$, $w_{0,t}$ and $w_{1,t}$ are always positive. Consequently, the probabilities $q_0$, $q_1$ and $p_k$ are nonnegative for all vales of $k$.
        \item \textit{Normalization constraint.} We need to show that the strategy probabilities sum to one,~i.e.,
         \begin{equation*}
        q_0+q_1+p_0 + \sum_{k=1}^{\mu_t}p_k=\frac{w_{0,t}+w_{1,t}+v_{0,t}+\sum_{k=1}^{\mu_t}(s_k -s_{k-1})}{D}=1.
        \end{equation*}
        
         The telescoping summation $\sum_{k=1}^{\mu_t} s_k - s_{k-1}$ simplifies to $s_{\mu_t}$, so we obtain  \begin{equation*}
         q_0+q_1+p_0 + \frac{s_{\mu_t}}{D}=1. 
        \end{equation*}
    \end{enumerate}
\end{proofof}

In order to prove that the protocol \hyperref[prot1]{$\mathcal{P}_1$} is optimal, we formulate the optimization problem as a linear program in Appendix~\ref{appA}. Using this construction, we determine the error bound on protocol \hyperref[prot1]{$\mathcal{P}_1$} in Lemma~\ref{optimal_val}.

\begin{lemma}\label{optimal_val}
    %The bounded error $\epsilon$ attained via protocol \hyperref[prot1]{$\mathcal{P}_1$} for simulation of any $n$-partite \textsf{THRESHOLD} box is $\epsilon=\frac{v_0}{D}.$ 
    The bounded error $\epsilon$ achieved by protocol \hyperref[prot1]{$\mathcal{P}_1$} in simulating any $n$-partite \textsf{THRESHOLD} box is given by
         \begin{equation*}
                      \epsilon = \frac{v_{0,t}}{D}.
         \end{equation*}
\end{lemma}
\begin{proofof}{Lemma~\ref{optimal_val}}
The first constraint of the linear program (\ref{min}) can be represented as 
\begin{equation*}
\sum_i p_i B_i=N_t^e
\end{equation*}
where $N_t^e$ is the erroneous \textsf{THRESHOLD} box with error $\delta_h$ in each row. The protocol \hyperref[prot1]{$\mathcal{P}_1$} fixes the strategies of the $n$ players, thus  
\begin{equation*}\label{1stconstraint}
 q_0 T_0+q_1 T_1 +\sum_{k=0}^{\mu_t} p_{k} B_{_k} =N_t^e.
\end{equation*}
For any threshold $t$ of $n$-partite \textsf{THRESHOLD} box, we compute the row wise error $\delta_h$ for $h \in \{0,t-1,t,n\}$ and for remaining rows, we consider three regions $1\leq h \leq \mu_t$, $\mu_t < h < t-1$ which is nonempty only when $\mu_t=n-t-1$ and lastly $t+1 \leq h \leq n-1$.

The first row of all strategies in the protocol has the entries $(1,0)$ except for strategy $B_0$ which has the first row entries as $(0,1)$ and the first row entries of $N_t^e$ are $(1-\delta_0,\delta_0)$. Similarly, the last row of all strategies in the protocol has the entries $(0,1)$ except for the strategy $B_0$ which has the last row entries as $(1,0)$ and the last row of entries of $N_t^e$ are $(\delta_n, 1-\delta_n)$.  The first and the last rows of strategies correspond to the following equations
\begin{align*}
    q_0+q_1+\sum_{k=1}^{\mu_t} p_k +\delta_0&=1,  &&p_0 - \delta_0=0,\\
    q_0+q_1+\sum_{k=1}^{\mu_t} p_k +\delta_n&=1
    &\textrm{and }&p_0 - \delta_n=0.
\end{align*}
This gives us $\delta_0=\delta_n=p_0=\frac{s_{\mu_t}+n-1}{D}.$ For $h=t-1$, the row entries of $T_0$ and all $B_k$ strategies are $(1,0)$, the row entries of $T_1$ are $\left(\frac{t-1}{n}, \frac{n-t+1}{n} \right)$ and the row entries of $N^e_t$ are $(1-\delta_{t-1},\delta_{t-1})$. The corresponding row error is $\delta_{t-1}=\frac{(n-t+1)q_1}{n}$ and since $q_1=\frac{np_0}{n-t+1}$, we get $\delta_0-\delta_{t-1} =0$.

For $h=t$ strategy $T_0$ contributes ${tq_0}/{n}$ to $\delta_h$ whereas there is no contribution from $T_1$ and the contribution from the bandwidth boxes is $\frac{n-t}{n}\sum_{k=n-t}^{\mu_t}p_k$ giving us
\begin{equation}\label{equation1}
    \delta_0-\delta_t=p_0-\frac{t}{n}q_0-\frac{n-t}{n}\sum_{k=n-t}^{\mu_t}p_k
\end{equation}
When $\mu_{t}=n-t-1$, the last term becomes $0$ and $\delta_t=p_0$ giving us $\delta_0-\delta_t=0.$ When $\mu_t=t-2,$ we get $q_0=p_0+s_{n-t}/D$ by equations (\ref{distn}) and (\ref{alpha_gamma}) and
$$\sum_{k=n-t}^{\mu_t}p_k=\frac{s_{\mu_t}-s_{n-t-1}}{D}$$
and since the equality $s_h=\frac{h}{n-h}(s_{h-1}+n-1)$ holds for all $1 \leq h \leq n-2$ by definition, the equation (\ref{equation1}) simplifies to
\begin{align*}
    \delta_0-\delta_t&=\frac{n-t}{n}(s_{n-t-1}+n-1)-\frac{t}{n}s_{n-t}\\
    &=\frac{t}{n}s_{n-t}-\frac{t}{n}s_{n-t}=0
\end{align*}
Thus, for any $t$, the row error is $\delta_t=p_0.$

For $1 \leq h \leq \mu_t,$ contribution from $T_0$ and $T_1$ is none for $\delta_h$ as their row entries are $(1, 0)$ and the row entries of $N^e_t$ are $(1-\delta_h,\delta_h)$, hence we get the row error $\delta_h$ as
\begin{equation}\label{eq_h}
    \delta_h=\left(1-\frac{h}{n} \right)\sum_{k=0}^{h-1}p_k + p_h + \frac{h}{n}\sum_{k=h+1}^{\mu_t}p_k
\end{equation}
Similarly for $t+1 \leq h \leq n-1$, the contribution from $T_0$ and $T_1$ is none for $\delta_h$ as their row entries are $(0, 1)$ and the row entries of $N^e_t$ are $(\delta_h,1-\delta_h)$, hence we get the row error $\delta_h$ as
\begin{equation}\label{eq_m}
    \delta_h=\frac{h}{n}\sum_{k=0}^{n-h-1}p_k+p_{n-h}+\frac{n-h}{n}\sum_{k=n-h+1}^{\mu_t}p_k
\end{equation}
when we compare the expression of $\delta_h$ in equations (\ref{eq_h}) and (\ref{eq_m}), there exists a reflection symmetry over the lower weights. Let $m=n-h$ where $m$ represents the number of $0's$ in the input bit string, then
$$\delta_h=\frac{n-m}{n}\sum_{k=0}^{m-1}p_k+p_{m}+\frac{m}{n}\sum_{k=m+1}^{\mu_t}p_k=\delta_{m}$$
where $1 \leq m \leq n-t-1$. Now we show that $\delta_0 -\delta_h \geq 0$ which holds for both $1 \leq h \leq \mu_t$ and $t+1 \leq h \leq n-1$, 
\begin{align}
    \delta_0-\delta_h&=p_0 -\left(1-\frac{h}{n} \right)\sum_{k=0}^{h-1}p_k - p_h - \frac{h}{n}\sum_{k=h+1}^{\mu_t}p_k \nonumber\\
    &=\frac{h}{n}p_0 -\left(1-\frac{h}{n} \right)\sum_{k=1}^{h-1}p_k - p_h - \frac{h}{n} \sum_{k=h+1}^{\mu_t}p_k\label{equation3}
\end{align}
Using the definition of the probabilities $p_k$ given in protocol \hyperref[prot1]{$\mathcal{P}_1$}, 
$$\sum_{k=1}^{h-1}p_k =\frac{s_{h-1}}{D}, \quad \text{and} \quad \sum_{k=h+1}^{\mu_{t}}p_k =\frac{s_{\mu_t}-s_{h}}{D}$$
the equation~(\ref{equation3}) simplifies as
$$\delta_0 -\delta_h = \frac{h}{nD}(s_{h-1}+n-1)-\frac{n-h}{nD}s_h $$
and since the equality $s_h=\frac{h}{n-h}(s_{h-1}+n-1)$ holds for all $1 \leq h \leq n-2$ by definition, we get $\delta_0-\delta_h=0$ implying that $\delta_h=p_0$ for all $1 \leq h \leq \mu_t$ and for all $t+1 \leq h \leq n-1$.

The set of values of $h$ where $\mu_t < h < t-1$ is nonempty only when $\mu_t=n-t-1$, There is no contribution from strategies $T_0$ and $T_1$ as their row entries are $(1,0)$,  and the difference $\delta_0-\delta_h$ has the following expression for $n-t \leq h \leq t-2$
\begin{align*}
    \delta_0-\delta_h &=p_0-\frac{n-h}{n} \sum_{k=0}^{\mu_t} p_k=\frac{s_{\mu_t}+n-1}{D}-\frac{n-h}{nD}(2s_{\mu_t}+n-1)\\
    &=\frac{h}{nD}(2s_{\mu_t}+n-1)-\frac{s_{\mu_t}}{D}
\end{align*}
Note that $\delta_0-\delta_h$ is a strictly increasing function of $h$ with positive slope and its minimum value can be computed at $h=n-t$ which simplifies the above expression as
\begin{equation*}
    \delta_0-\delta_{n-t}=\frac{1}{nD}((n-2t)s_{n-t-1}+(n-t)(n-1))
\end{equation*}
The inequality $\delta_0 -\delta_h \geq 0$ follows since $(n-t)(n-1)$ is always positive, and for $t >n/2$ the following inequality holds, 
$$s_{n-t-1} \leq \frac{(n-t)(n-1)}{(2t-n)}.$$
We conclude that $\delta_h=p_0$ for $h\in \{0,1,\ldots,\mu_t,t,t+1,\ldots,n\}$, $\delta_{t-1}=\frac{n-t+1}{n}q_1$ and when $\mu_t=n-t-1$, the row error $\delta_h$ for $\mu_t < h \leq t-2$ is given as
$$\delta_{h}=\frac{n-h}{n}\sum_{k=0}^{\mu_t}p_k.$$
This completes our proof that $\epsilon=
\max_{h}\{\delta_h\}=p_0=\frac{v_{0,t}}{D}$ obtained via protocol \hyperref[prot1]{$\mathcal{P}_1$}.
\end{proofof}

%\section{Protocol \hyperref[prot1]{$\mathcal{P}_1$} is Optimal for Simulating Distribution}\label{sim_pr}
\section{Protocol \texorpdfstring{\hyperref[prot1]{$\mathcal{P}_1$}}{P1} is Optimal for Simulating Distribution}
\label{sim_pr}

We now prove our main result about the optimality of protocol \hyperref[prot1]{$\mathcal{P}_1$} from Theorem~\ref{thm1}, which we restate here.

\thmone*
\begin{proofof}{Theorem \ref{thm1}}
The value of the linear program~(\ref{min}) is proven in Lemma~\ref{optimal_val}. The optimality of the protocol \hyperref[prot1]{$\mathcal{P}_1$} can be shown by first defining the dual matrix $Q$ as follow,
\begin{equation*}\label{qQ}
q_{h,p}=\frac{sgn_{h,p}}{D}\binom{n}{h}\begin{cases}
    0 & \text{if } t=h+p+1 (\text{mod } 2)\\
    colour_h & \text{otherwise}
\end{cases}
\end{equation*}
where $h$ is the hamming weight of the input bit string of length $n$, $p$ is the parity of output bit string, $sgn_{h,p}=-noise_{h,p}$, $\tilde{D}=\sum_{h=0}^n \binom{n}{h} colour_h$ is the normalization factor and $colour_h$ is defined as follows
$$colour_h=\begin{cases}
    red_t & \text{if } 0 \leq h \leq t-2\\
    blue_t & \text{if } (h=t-1)\lor (h=t)\\
    yellow_t & \text{if } t+1 \leq h \leq n\\
\end{cases}$$
The colours $\{red_t,blue_t,yellow_t\}$ are defined as follows.
\begin{align}
    red_t&=\begin{cases}
        1-\frac{s_{n-t}}{n-1} &  \text{if } s_{n-t} \leq n-1\\
        0 &  \text{if } s_{n-t} > n-1\\
        yellow_{t+1} & \text{if } t=\frac{n}{2}
    \end{cases} \label{red} \\
    blue_t&=\begin{cases}
        \frac{s_{\mu_t+1}}{n-1} & \text{if } t\neq \frac{n}{2}\\
        blue_{t+1} & \text{if } t = \frac{n}{2}
    \end{cases} \label{blue} \\
    yellow_t&=\begin{cases}
        \frac{s_{\mu_t+1}}{n-1} & \text{if } s_{n-t} \leq n-1\\
        1 & \text{if }  s_{n-t} > n-1\\
        red_{t+1} & \text{if } t=\frac{n}{2}
    \end{cases} \label{yellow}
\end{align}
See Appendix \ref{pf_dual} for proof of Dual optimal value that is 
$Q \cdot N_t=\frac{blue_t}{\tilde{D}}\binom{n-1}{t-1}.$

We use the following two identities to show that the optimal value of the primal~(\ref{min}) and dual~(\ref{max}) match i.e. $\epsilon=Q\cdot N_t$,
\begin{align*}
    s_{\mu_t+1}&=\frac{\mu_t+1}{n-\mu_t-1}(s_{\mu_t} +n -1) \\
    \tilde{D}&=\frac{ (\mu_t+1)}{(n-1)(n-\mu_t-1)}\binom{n-1}{t-1}D 
\end{align*}
Plugging these identities into equation $Q \cdot N_t=\frac{s_{{\mu_t} +1}}{(n-1)\tilde{D}}\binom{n-1}{t-1},$
\begin{align*}
    Q \cdot N_t&=\frac{\mu_t+1}{(n-1)(n-\mu_t-1)}(s_{\mu_t} +n -1)\frac{(n-1)(n-\mu_t-1)}{\binom{n-1}{t-1} (\mu_t+1)D}\binom{n-1}{t-1}\\
    &=\frac{s_{\mu_t} + n -1}{D}=\epsilon.
\end{align*}
\end{proofof}

Protocol~\hyperref[prot1]{$\mathcal{P}_1$} gives the following bounded error $\epsilon$ to simulate the $5$-partite \textsf{PR} box where we have $n=t=5$, 
\begin{equation}\label{err_p1}
    \epsilon=\frac{15}{116} \approx 0.1293.
\end{equation}
As the optimal error throughout the box is uniform, the corresponding winning probability is $p_{win}=1-\epsilon=101/116 \approx 0.8707$ and the corresponding value is $V=43/58 \approx 0.7414.$

Note that protocol \hyperref[prot1]{$\mathcal{P}_1$} is optimal if we fix a bipartition $(n-1,1)$ of the $n$ players where they are allowed to share at most $(n-1)$-partite \textsf{NLB}s. Let Alice be the player who produces her output locally while the $n-1$ players make a group $B$ and share an \textsf{NLB} strictly less than $(n-1)$-partite in a non-adaptive strategy, the remaining players are still not allowed to share a nonlocal resource with Alice. For example if the group $B$ has $4$ players and they share a tripartite nonlocal resource in a strategy then the remaining one player in the group cannot share a nonlocal resource with Alice. Similarly, if the players in group $B$ share a bipartite nonlocal resource in a strategy then the remaining two players can share a bipartite nonlocal resource between themselves only but not with Alice. This restriction holds for all $(n-1,1)$ strategies. However, it does not hold for a general bipartition $(n-k,k)$ strategy with $k \neq 1$ where if the players share an $(n-k)$-partite \textsf{NLB} then the remaining players are also allowed to share $k$-partite \textsf{NLB} for all $k$. Hence, for a general bipartition $(n-k,k)$ where $1 \leq k \leq n/2$, the protocol \hyperref[prot1]{$\mathcal{P}_1$} does not achieve a minimum bounded error, as shown by the counter example in  Lemma~\ref{counter_eg}.

We propose an alternate protocol for a $5$-partite \textsf{PR} box where one player is not completely local.
\begin{protocol}[$\mathcal{P}_2$]\label{prot2}
In the first five strategies, a player is fixed uniformly and outputs deterministically. The remaining $4$ players share nonlocal boxes to produce their output bits. The last strategy corresponds to two groups of $3$ and $2$ players respectively such that players share a nonlocal box within each group.
 \begin{figure}[t]
            \centering
            \includegraphics[width=0.4\linewidth]{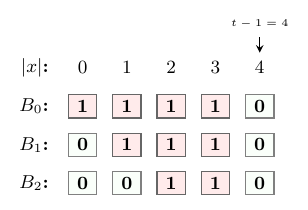}
            \caption{The entries $0$ and $1$ represent the output parity $a_{|x|}$ of $(n-1=4)$-partite bandwidth boxes $\mathcal{B}_k$ when $n=t=5$ and $0\leq k \leq 2$}
            \label{counter_eg_visual}
        \end{figure}
    \begin{enumerate}
        \item All players always output $0$ with probability $p_1=\frac{166}{1296}$.
        \item The fixed player always outputs $0$ and the group of 4 players use a $4$-partite \textsf{PR} box with probability $p_2=\frac{830}{1296}.$
        \item The fixed player always outputs its input bit and the group of 4 players use bandwidth boxes~(\ref{bandwidth_defn}) for $k\in \{0,1,2\}$ with probabilities $p_3=\frac{166}{1296}, p_4=\frac{31}{1296}$ and $p_5=\frac{11}{1296}$ respectively. The visual representation of the boxes is provided in Figure~\ref{counter_eg_visual}.
    
        \item The group of $2$ players use a \textsf{PR} box and the group of $3$ players use a nonlocal box define as 
        $$f(x)=\begin{cases}
            1 & \text{if } |x|=2\\
            0 & \text{otherwise }\\
        \end{cases}$$
        with probability $p_6=\frac{92}{1296}$ where $x \in \{0,1\}^3.$
    \end{enumerate}
\end{protocol}
We can verify that protocol \hyperref[prot2]{$\mathcal{P}_2$} is a valid protocol as each probability lies within the range $[0,1]$ and the distribution over the strategies satisfies the normalization constraint.
\begin{lemma}\label{counter_eg}
    Protocol \hyperref[prot2]{$\mathcal{P}_2$} attains a lower bounded error for a $5$-partite \textsf{PR} box than the protocol \hyperref[prot1]{$\mathcal{P}_1$}.
\end{lemma}
\begin{proofof}{Lemma~\ref{counter_eg}}
    The players use protocol \hyperref[prot2]{$\mathcal{P}_2$} to simulate a $5$-partite \textsf{PR} box $N_5$. The left hand side of the constraint $\sum_i p_i B_i=N_5+ \epsilon' Noise_5$~(\ref{min}) for protocol \hyperref[prot2]{$\mathcal{P}_2$} is represented by
{\footnotesize \begin{align*}\label{simBox}
p_1 \begin{pmatrix}
 1 & 0 \\
 1 & 0 \\
 1 & 0 \\
 1 & 0 \\
 1 & 0 \\
 1 & 0 \\
\end{pmatrix} +p_2 
\begin{pmatrix}
  1 & 0 \\
1 & 0 \\
 1 & 0 \\
 1 & 0 \\
 0.8 & 0.2 \\
 0 & 1 \\
\end{pmatrix}  +p_3\begin{pmatrix}
     0 & 1 \\
     0.2 & 0.8 \\
     0.4 & 0.6 \\
     0.6 & 0.4 \\
     1 & 0 \\
     0 & 1 
\end{pmatrix} 
    + p_4\begin{pmatrix}
       1 & 0 \\
       0 & 1 \\
       0.4 & 0.6 \\
       0.6 & 0.4 \\
       1 & 0 \\ 
       0 & 1 
\end{pmatrix}+ p_5\begin{pmatrix}
     1 & 0 \\
     0.8 & 0.2 \\
     0 & 1 \\
     0.6 & 0.4 \\
     1 & 0 \\
     0 & 1 
\end{pmatrix} + p_6\begin{pmatrix}
   1 & 0 \\
   1 & 0 \\
   0.6 & 0.4 \\
   0.1 & 0.9 \\
   1 & 0 \\
   0 & 1 
\end{pmatrix}
\end{align*}
}
where the probabilities $p_i$ are 
\begin{align*}
    &p_1=\frac{166}{1296}, \quad p_2=\frac{830}{1296}, \quad p_3=\frac{166}{1296}, \\
    &p_4=\frac{31}{1296}, \quad p_5=\frac{11}{1296}, \quad \text{and} \quad p_6=\frac{92}{1296}
\end{align*}
which simplifies to
$$N_5+\epsilon' Noise_5=\frac{1}{1296}\bordermatrix{
 & 0 & 1 \cr
0 & {1130} &  {166}\cr
1 & {1130} &  {166}\cr
2& {1130} &  {166}\cr
3& {1130} &  {166}\cr
4& {1130} &  {166}\cr
5& {166} &  {1130}\cr
} $$
and hence the corresponding bounded uniform error is $\epsilon'=\frac{166}{1296} \approx 0.1281$. 

Note that $\epsilon'$ is strictly less than the bounded error $\epsilon=0.1293$~(\ref{err_p1}) achieved via protocol \hyperref[prot1]{$\mathcal{P}_1$}. The corresponding winning probability is $p_{win}=1-\epsilon'=1130/1296 \approx 0.8719$ and the value of the game becomes $V=241/324  \approx0.7438$. 
\end{proofof}
\section{Simulating the Value}\label{sim_val}
The maximum value of the simulated $n$-partite \textsf{THRESHOLD} box does not always correspond to the minimum simulation bounded error $\epsilon$ of its probability distribution as shown in Table~\ref{sim_vs_dist}. We provide optimal simulation value for $(n-1,1)$ grouping and show its optimality over general bipartition $(n-k,k)$ in the following Theorem.
\thmtwo*
\begin{proofof}{Theorem~\ref{thm_val}}
 \begin{figure}[t]
        \centering
        \includegraphics[width=0.7\linewidth]{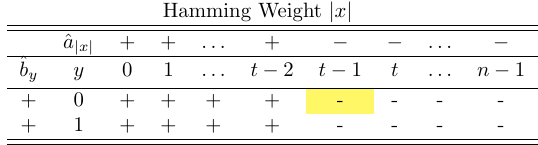}
        \caption{The entries $+$ and $-$ in the table represent the combined output parity $0$ and $1$ of $n$ players respectively when $n-1$ players share an $(n-1)$-partite \textsf{THRESHOLD} box with threshold $t-1$ and the remaining player always outputs $+$ in order to simulate $n$-partite \textsf{THRESHOLD} box for threshold $t$.}
        \label{table_sim_val}
    \end{figure}
    We present the strategy of players in $(n-1,1)$ bipartition that attains the optimal value $V^*.$ WLOG, one player is fixed uniformly who always outputs $0$ and the group of $n-1$ players share an $(n-1)$-partite \textsf{THRESHOLD} box~(\ref{thr_fn}) which has threshold $t-1$. The strategy corresponds to the strategy $T_1$ provided in ~\hyperref[prot1]{$\mathcal{P}_1$}. Let the input to the group be $x \in \{0,1\}^{n-1}$ and $y \in \{0,1\}$ be the input to the remaining player. Let $a_{|x|}$ and $b_y$ represent the outputs of the players such that
    $$a_{|x|}=a_{x_1}\oplus \ldots \oplus a_{x_{n-1}}.$$
     When the length of the input string to the $n$ players is $t-1$ then there are two possibilities that either $y=0$ and $|x|=t-1$ or $y=1$ and $|x|=t-2$. Since $b_y=0$ for all $y$, and $a_{t-1}=1$, there will be $\binom{n-1}{t-1}$ erroneous input bit strings determined by the output parity $b_0 \oplus a_{t-1}=1$ of the simulation as shown in the Figure~\ref{table_sim_val}. The value~(\ref{value}) of the $n$-partite \textsf{THRESHOLD} box for this combined strategy is given as
    $$V^*=1-\frac{1}{2^{n-1}}\binom{n-1}{t-1}.$$

    Next we show that any general bipartite $(n-k,k)$ strategy will have at least $\binom{n-1}{t-1}$ error inputs. It is sufficient to consider $1 \leq k \leq \frac{n}{2}$ and $\frac{n}{2} \leq t \leq n$ due to symmetric nature of the \textsf{THRESHOLD} box and hence $t \geq k$. The group with $k$ players always outputs $0$ and the group with $n-k$ players share an $(n-k)$-partite \textsf{THRESHOLD} box~(\ref{thr_fn}) with threshold $t-k$. By induction hypothesis, there will be $2^{n-1} \delta'$ input bit strings with error as $k$ varies from $1$ to $\frac{n}{2}$ where 
\begin{align*}
    \delta'=\frac{1}{2^{n-1}}\sum_{i=1}^k \sum_{j=0}^{i-1} \binom{n-k}{t-i}\binom{k}{j}
\end{align*}
and the simulation value of $n$-partite \textsf{THRESHOLD} box is $V=1-\delta'.$ When $k=1$, the simulation error becomes $\delta'=\delta$ and $V=V^*$. This completes our proof.
\end{proofof}
It is interesting to note that Theorem \ref{thm_val} does not hold for the general class of \textsf{XOR} nonlocal boxes. Let the function $f(h)$ represent a $4$-partite non-Threshold symmetric \textsf{XOR} box given by
    \begin{equation}\label{XOR}
        f(h)=\begin{cases}
            1 & h=3\\
            0 & \textit{otherwise}
        \end{cases}
    \end{equation}
    where $h$ represents the Hamming weight of the input bit string. Let $x=x_1 x_2 x_3$ be the input bit string for the group of $3$ players and $y$ be the input bit for the last player in the bipartition $(3,1)$ then $h=|x|+y$. The optimal strategy presented in Theorem~\ref{thm_val} for $(3,1)$ is that the players within the group share a tripartite \textsf{PR} box to produce their output and the last player always outputs zero. Table~\ref{counter_eg_tb} shows the $4$ out of $16$ input bit strings which produce incorrect output parity.
    \begin{table}[t]
    \centering
    \begin{tabular}{c |  c  c c c }
     $x_1 x_2 x_3y$ & ${a}_{x}$ & ${b}_y$ & ${a}_{x} \oplus {b}_{y}$ & $f(h)$  \\
\hline
$0111$ & 0 & 0 & 0 & 1 \\
$1011$ & 0 & 0 & 0 & 1\\
$1101$ & 0 & 0 & 0 & 1\\
$1111$ & 1 & 0 & 1 & 0\\
    \end{tabular}
    \caption{The input bit strings $x_1 x_2 x_3y$ on which the optimal  $(3,1)$ bipartite strategy gives incorrect output i.e. ${a}_{x} \oplus {b}_{y} \neq f(h)$.}
   \label{counter_eg_tb}
\end{table}
The maximum value of the simulated \textsf{XOR} box~(\ref{XOR}) is $V=2(3/4)-1=0.5.$ \\
We provide a bipartite strategy which attains a higher simulation value of non-threshold \textsf{XOR} box~(\ref{XOR}) in the following lemma.
\begin{lemma}\label{counter_eg2}
    The simulated value of any $n$-partite \textsf{XOR} box  in general for the bipartition $(n-1,1)$ is not maximum over all possible bipartitions within Svetlichny's framework.  
\end{lemma}
\begin{proofof}{Lemma~\ref{counter_eg2}}
    We provide a counter example by considering the bipartition $(2,2)$ for the non-threshold \textsf{XOR} box~(\ref{XOR}). Players within each group share a \textsf{PR} box. The combined strategy of both groups have the following matrix representation
 \begin{equation*}\label{(2,2)XOR}
         \bordermatrix{
     & 0 & 1 \cr
     0 & 1 & 0 \cr
     1 & 1 & 0 \cr
     2 & {2}/{3} & {1}/{3} \cr
     3 & 0 & 1 \cr
     4 & 1 & 0 
    }
    \end{equation*}
where the players win the game on $14$ out of $16$ input bit strings and the value of the simulated box is $0.75$ which is strictly higher than the value $V=0.5$ obtained for the bipartition $(3,1)$.
\end{proofof}

\section{Discussion}

Our definition of the bandwidth box~(Equation~\ref{bandwidth_defn}) is specific to the class of $n$-partite \textsf{THRESHOLD} boxes. The optimal boxes in Protocol \hyperref[prot1]{$\mathcal{P}_1$} consist of bandwidth boxes and $(n-1)$-partite \textsf{THRESHOLD} boxes. This raises the natural question of whether bandwidth boxes can be defined for an arbitrary \textsf{XOR} box. The proof of Lemma~\ref{XOR_gen} shows that for a general $f(x,y)$, the strategy $S_{a,0}$ produces an erroneous output exactly on the inputs $(x,a \oplus 1)$ with $f(x,0) \neq f(x,1)$ and the strategy $S_{a,1}$ produces an erroneous output exactly on the inputs $(x,a \oplus 1)$ with $f(x,0)=f(x,1)$. For \textsf{THRESHOLD} boxes, $f(x,0) \neq f(x,1)$ whenever $|x|=t-1$, the weight where a bandwidth box is correct for both values of $y$. For a general $f(x,y)$, a strategy in which the first player outputs $y$ can be made correct for both values of $y$ exactly on the inputs $x$ with $f(x,0)\neq f(x,1)$. For all other $x$, we have the freedom to choose which value of $y$ a bandwidth box simulates correctly.

Beyond the $(n-1,1)$ bipartition, protocol \hyperref[prot2]{$\mathcal{P}_2$} achieves a smaller bounded error than \hyperref[prot1]{$\mathcal{P}_1$} for the $5$-partite \textsf{PR} box by taking a convex combination of $(4,1)$ bipartite strategies with a $(3,2)$ bipartite strategy. The $(4,1)$ bipartite strategies also use bandwidth boxes. This leads us to ask whether bandwidth boxes can serve as units of multipartite nonlocality. One approach to investigate in this direction is to define bandwidth boxes for all symmetric \textsf{XOR} boxes and then generalize the definition to any arbitrary \textsf{XOR} box. A next step would be to find the optimal bounds on the bounded error with a general $(n-k,k)$ bipartition of the $n$ players where $1 \leq k \leq n-1$.

Forster and Wolf~\cite{Forster11a} investigate if a finite set of bipartite boxes can simulate every no-signalling correlation wired adaptively.  They show that this holds for bipartite target correlations with \textsf{PR} boxes as resource, while nonadaptive protocols on bipartite boxes are limited to constant accuracy for a $5$-partite GHZ type target correlation. Any protocol in which each player shares at most $m$ boxes has a simulation distance $\Omega(1/m)$. In our case, we limit the size of the boxes rather than their quantity. The boxes are at most $(n-1)$-partite \textsf{XOR} boxes. In each run, they are shared according to a single bipartition, whereas the wiring used by Forster and Wolf~\cite{Forster11a} is unrestricted. Our target correlations are symmetric \textsf{THRESHOLD} boxes and our bounded error equals their simulation distance. We obtain the exact optimal value of the bounded error in Lemma~\ref{optimal_val}. The scalings are not directly comparable as $n$ represents the number of players in our setting whereas $m$ represents the number of resources accessible to each player and our error is achievable via protocol \hyperref[prot1]{$\mathcal{P}_1$} whereas theirs is a lower bound.

\begin{figure}
    \centering
    \includegraphics[width=0.75\linewidth]{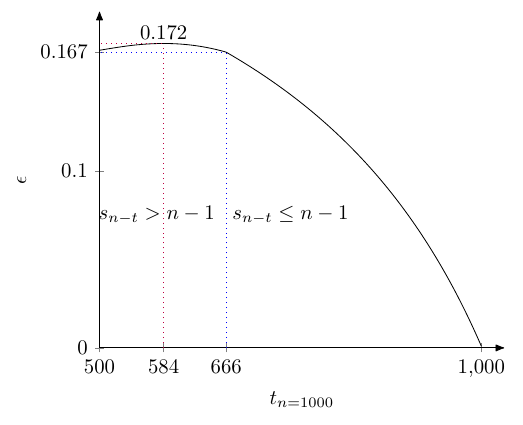}
    \caption{The curve shows the behavior of the optimal bounded error $\epsilon_n(t)$ on simulation of  $n=1000$-partite \textsf{THRESHOLD} box distribution where threshold $t$ varies from $500$ to $1000$. The maximum error $0.172$ is achieved around $t=(2-\sqrt{2})\,n$ and there is a parabola like curve between $\frac{n}{2} \leq t \leq \frac{2n}{3}$. The inequality $s_{n-t} > n-1$ changes to $s_{n-t} \leq n-1$ at the threshold $t=\frac{2n}{3}$.}
    \label{asymptotic_error}
\end{figure}
\begin{figure}
    \centering
    \includegraphics[width=0.75\linewidth]{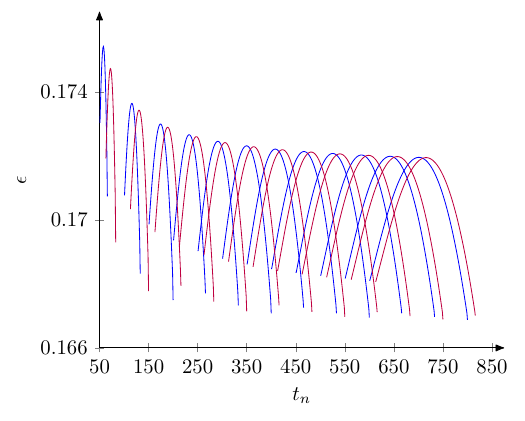}
    \caption{The parabola-like curves represent the behavior of the optimal bounded error $\epsilon_n(t)$ for some fixed values of $n$ i.e $n \in \{100,125,200,225,\ldots,1200,1225\}$, the threshold $t$ varies for all $\frac{n}{2} \leq t \leq \frac{2n}{3}$ and $s_{n-t}>n-1$. The blue curves are for the even values of $n$ and red curves are for the odd values of $n$.}
    \label{parabola}
\end{figure}

The asymptotic behaviour of the optimal bounded error $\epsilon$ is represented in Figure~\ref{asymptotic_error} for bipartition $(n-1,1)$ by fixing $n=1000$ while the threshold varies for $ t \in [500, 1000].$ The curve $\epsilon(t)$ is parabola-like for $t \in [500,666]$ and then decreases monotonically for $t \in (666,1000].$ The threshold $t=666$ is also the point of separation where the inequality $s_{n-t} > n-1$ flips. The maximum value  $\epsilon(t)=0.172$ is achieved for $t=584$ while $\epsilon(t)\approx 1/6$ for $t=500$ and $t=666.$ Recall that Brassard~\emph{et al.}~\cite{Brassard05} prove a limit on quantum nonlocality via the principle of trivial communication complexity using the computation of nonlocal \textsf{MAJORITY}. Our results suggest that the threshold $t=(2-\sqrt{2})n$ could be a better candidate to evaluate the limit on trivial communication since it appears to be a more difficult function to compute when complete information is not available. The analytical proofs of the asymptotic values of $\epsilon_n(t)$ in the limit of $n$ are given in Appendix \ref{error_Symm}.

\bibliographystyle{plainnat}
\bibliography{references}

\appendix
\section{LP for Optimization of Bounded Error}\label{appA}
We formulate the following linear program to minimize the bounded error $\epsilon$ (\ref{ep_defn_eq}) over the class of at most $(n-1)$-partite \textsf{NLB}s. Since $\epsilon=\max_{h} \{\delta_{h}\}$ where $\delta_h$ is the error in each $h^{th}$ row of the perfect \textsf{THRESHOLD} box, let us define a slack variable $\epsilon_h=\epsilon-\delta_h \geq 0$.
\begin{equation}\label{min}
\begin{split}
&\min \epsilon \\
\text{ subject to:}&\\
&\sum_i p_i B_{h,p}^i - (\epsilon - \epsilon_h) noise_{h,p} = n_{h,p}\\&
 \sum_i p_i =1\\
 & p_i \geq 0, \quad \epsilon \geq 0, \quad \epsilon_h \geq 0
\end{split}
\end{equation}
where $n_{h,p}$ are the entries of the $n$-partite \textsf{THRESHOLD} box $N_{t}$ for threshold $t$, $noise_{h,p}$ are the entries of the perfect noise box $Noise_t$ of $N_t$, $B_{h,p}^i$ are the entries of the matrix $B_i$ representing the combined strategy of the $n$ players where $n-1$ player utilize at most $(n-1)$-partite \textsf{NLB} and $p_i$ is the probability distribution over $B_i$. 

\textit{\textbf{Conversion to the dual: }}The dual linear program of the primal (\ref{min}) has the variable matrix $Q$ which has entries $q_{h,p}$. Since the objective function of the primal has no contribution of the variables $p_i$ and $p_i \geq 0$, the first constraint of the dual is $Q \cdot B_i \leq 0$. The coefficient of $\epsilon$ is $1$ in the objective function of the primal and $\epsilon \geq 0$ which gives the second constraint of the dual $-Q \cdot Noise_t \leq 1.$ The last constraint simply states that the dot product of any arbitrary row of the dual matrix Q and the associated row of $Noise_t$ is upper bounded by $0$. It is implied by the allowance of any arbitrary error $\delta_h$ on each row as long as it is bounded by $\epsilon$. There is $0$ on the right hand side because $\epsilon_h$ have no contribution in the objective function of the primal. 

\begin{equation}\label{max}
\begin{split}
&\max Q \cdot N_{t} \\
\text{ subject to:}& \\
& Q \cdot B_i \leq 0 \quad \forall B_i\\
& -Q \cdot Noise_t \leq 1\\
& q_{h,0}noise_{h,0} + q_{h,1}noise_{h,1} \leq 0 \quad \forall h  \\
& q_{h,p} \text{ is unrestricted}
\end{split}
\end{equation}
We prove the optimality of the lower bound $\epsilon$ provided in Theorem \ref{thm1} by using the primal (\ref{min}) and dual (\ref{max}) linear programs.
\section{Proof of Dual LP}\label{pf_dual}
The entries of the variable matrix $Q$ in our solution are defined as follows
\begin{equation}\label{q_def}
    q_{h,p}=\frac{sgn_{h,p}}{\tilde{D}}\binom{n}{h}\begin{cases}
    0 & t=h+p+1 (\text{mod } 2)\\
    colour_h & \text{otherwise}
\end{cases}
\end{equation}
where $sgn_{h,p}=-noise_{h,p}$ and $colour_h=\begin{cases}
    red_t & 0\leq h \leq t-2\\
    blue_t & (h=t-1)\lor (h=t)\\
    yellow_t & h \geq t+1
\end{cases}.$\\
The colours $red_t$, $blue_t$ and $yellow_t$ are defined case wise in Protocol \hyperref[prot1]{$\mathcal{P}_1$}.
We prove the first constraint of the linear program (\ref{max}) in the following Lemma.
\begin{lemma}\label{dual_const1}
    Let $N_i$ be the $(n+1) \times 2$ matrix representing the combined strategy of $n$ players where $n-1$ players use an \textsf{NLB} to produce their outputs and the $n^{th}$ player chooses the output deterministically then 
    $$Q \cdot N_i \leq 0$$
    where the dual matrix $Q$ is defined above.
\end{lemma}
\begin{proofof}{Lemma \ref{dual_const1}}
   By the construction of the dual matrix $Q$, we see that $q_{t-1,0}$ and $q_{t,1}$ are $0$. This means that these rows will not have any contribution in the concerned matrix dot product (mdp). Let $a_h$ be the output of the $(n-1)$-partite \textsf{NLB} and $b_0, b_1$ be the outputs of the $n^{th}$ player. Thus the output parity of $N_i$ is represented as $a_{h-1} \oplus b_1$ and $a_{h}\oplus b_0$ corresponding to the $h$ row of $N_i$. The class of $(n-1)$-partite \textsf{NLB}s into two cases.
   \begin{enumerate}
       \item[\textbf{Case 1: }] \textbf{$(n-1)$-partite \textsf{NLB} produces perfect output on rows $h=t-1$ and $h=t$.}\\
   The \textsf{NLB} outputs $0$ when $h=t-1$ and $1$ when $h=t$ with certainty implying
  $$a_{t-1} \oplus b_0=0, \quad \text{and} \quad a_{t-1} \oplus b_1=1$$
  combining the two equations gives $b_0 \oplus b_1=1$ which in other words mean that the last player produces different outputs on different inputs and hence $a_h \oplus b_0 = a_{h} \oplus b_1 \oplus 1$ for all $0 \leq h \leq n-1.$ Every row $h$ of parity $p$ is paired with a row $h+1$ of parity $1-p.$ Within each colour region (away from its boundary), the paired rows $(h,p)$ and $(h+1,1-p)$ have opposite sign contributions of equal magnitude in $Q \cdot N_i$ and consequently they cancel. This cancellation covers all rows with $0 \leq h < t-2$ (red) and $t < h \leq n$ (yellow).

The two boundary rows not covered by generic cancellation are  $(t-2,0)$ and $(t,1).$ From the case hypothesis $a_{t-2} \oplus b_1=0$ and $a_{t-2} \oplus b_0=1,$ so row $(t-2,0)$ in fact has output parity $1$ and the contribution attributed to parity $0$ at $h=t-2$ vanishes. An identical argument handles $(t,1)$. Hence, every term cancels or vanishes, and $Q \cdot N_i=0.$
   \item[\textbf{Case 2: }] \textbf{: $(n-1)$-partite \textsf{NLB} produces imperfect output on rows $h=t-1$ and $h=t$.}\\
   We bound $Q\cdot N_i$ by first establishing that the maximum over this case is attained when \emph{every other} row is perfect. The definition (\ref{q_def}) gives $q_{h,p} \geq 0$  whenever  $N_t(h,p)=1$ and $q_{h,p} \leq 0$  whenever $N_t(h,p)=0.$ Thus, at each row $h$, the contribution to $Q\cdot N_i$ is maximized when the box's output at $h$ agrees with $N_t(h,p)$ (a nonnegative contribution $q_{h,N_t(h,p)}$); disagreeing at $h$ instead selects the complementary entry $q_{h,1-N_t(h,p)}$, which is non-positive. Any row deviating from $N_t$ therefore either reduces a nonnegative contribution or makes a nonpositive contribution more negative and in either case the row's contribution cannot increase. Hence, for an upper bound, assume all rows other than possibly $t-1$ are perfect, so
\begin{align*}
a_t \oplus b_1 &= 1, \\
b_0 &= b_1, \\
a_{t-1}\oplus b_0 &= 0.
\end{align*}
The symmetric assumption; perfection everywhere except at $t$, is handled identically. Hence, evaluating $Q \cdot N_i$ while dropping the common factor $1/\tilde{D}$ gives
\begin{equation}
Q \cdot N_i = red_t\sum_{h=0}^{t-2}\binom{n-1}{h} - blue_t\binom{n-1}{t-1} + yellow_t\sum_{h=t}^{n-1}\binom{n-1}{h}. \label{eq6}
\end{equation}
The matrix dot product can be further simplified by using definition of the colours (\ref{red}, \ref{blue}, \ref{yellow}).
\begin{enumerate}
    \item Consider $s_{n-t} \leq n-1$, then 
    $$red_t= 1-\frac{s_{n-t}}{n-1},\quad 
        blue_t=\frac{s_{t-1}}{n-1}, \quad
        yellow_t=\frac{s_{t-1}}{n-1}.$$
    plugging them into (\ref{eq6}) gives us
    \begin{equation}\label{eq7}
        Q \cdot N_i = \left(1-\frac{s_{n-t}}{n-1}\right)\sum_{h=0}^{t-2}\binom{n-1}{h} - \frac{s_{t-1}}{n-1}\binom{n-1}{t-1} + \frac{s_{t-1}}{n-1}\sum_{h=t}^{n-1}\binom{n-1}{h}
    \end{equation}
    By using the definition $s_j=\frac{n-1}{\binom{n-1}{j}}\sum_{h=0}^{j-1}\binom{n-1}{h}$, and the identities
    $$\binom{n-1}{n-t}=\binom{n-1}{t-1} \quad \text{and} \quad \sum_{h=0}^{n-t-1} \binom{n-1}{h}=\sum_{h=t}^{n-1} \binom{n-1}{h}$$
    we get 
    $$s_{t-1}=\frac{n-1}{\binom{n-1}{t-1}}\sum_{h=0}^{t-2}\binom{n-1}{h} \quad \text{and} \quad      s_{n-t}=\frac{n-1}{\binom{n-1}{t-1}}\sum_{h=t}^{n-1}\binom{n-1}{h} $$
    Plugging $s_{t-1}$ and $s_{n-t}$ into (\ref{eq7}) gives $Q \cdot N_i=0$
    \item Let $s_{n-t} > n-1$, then
    $$red_t= 0,\quad 
        blue_t=\frac{s_{n-t}}{n-1}, \quad
        yellow_t=1.$$
        Thus, equation (\ref{eq6}) simplifies as
        \begin{align*}
            Q \cdot N_i &=  - \frac{s_{n-t}}{n-1}\binom{n-1}{t-1} + \sum_{h=t}^{n-1}\binom{n-1}{h}\\
            &= -\sum_{h=t}^{n-1}\binom{n-1}{h} + \sum_{h=t}^{n-1}\binom{n-1}{h}=0
        \end{align*}
    \item Let $t=\frac{n}{2}$ where $n$ is even, then
         $$red_t= yellow_{t+1},\quad 
        blue_t=blue_{t+1}, \quad
        yellow_t=red_{t+1}.$$
       The dual matrix of \textsf{MAJORITY} function for even $n$ has a reflection symmetry with the dual matrix of threshold $t={n}/{2}+1$. The physical interpretation of the reflection symmetry is every player flips his input bit and subsequently flips his output parity going from threshold $t=n/2+1$ to $t=n/2$ mapping $(h,p) \to (n-h,1-p)$ of the dual matrix causing row reversal and column swap of the dual matrices $Q_{n/2}$ and $Q_{n/2+1}.$ Since, the uncertainty zone centered around the threshold is symmetric, the transition difficulty remains invariant
       $$blue_{n/2}=blue_{n/2+1}$$
       and since $\tilde{D}=\sum_{h=0}^n\binom{n}{h} colour_h$ we have  
       $$\binom{n}{h}=\binom{n}{n-h},$$
       thus, the total weighted sum of the colors across the binomial distribution remains identical $\tilde{D}_{n/2}=\tilde{D}_{n/2+1}.$ The remaining proof of $Q \cdot N_i=0$ follows depending on whether $s_{n/2+1} \leq n-1$ or $s_{n/2+1} > n-1$.
\end{enumerate}
\end{enumerate}
\end{proofof}
The second constraint (\ref{max}); $-Q\cdot Noise_t \leq 1$ for the dual matrix $Q$ (\ref{q_def}) is shown as follows.
    \begin{align*}
        -Q \cdot Noise_t&= -\sum_{h=0}^n \sum_{p=0}^1  noise_{h,p} q_{h,p}\\
        &=-\frac{1}{\tilde{D}}\sum_{h=0}^n \sum_{p=0}^1 -(noise_{h,p})^2 \delta(t \text{ mod } 2, h+p\text{ mod } 2) \binom{n}{h} colour_h\\
        &=\frac{1}{\tilde{D}}\sum_{h=0}^n \sum_{p=0}^1 \delta(t \text{ mod } 2, h+p\text{ mod } 2) \binom{n}{h} colour_h
    \end{align*}
    The term $\delta(t \text{ mod } 2, h+p\text{ mod } 2)$ implies that one of the entries in each row of the dual matrix $Q$ is $0$ which simplifies the expression as follows
    $$\sum_{h=0}^n \sum_{p=0}^1 \delta(t \text{ mod } 2, h+p\text{ mod } 2) \binom{n}{h} colour_h=\sum_{h=0}^n \binom{n}{h} colour_h=\tilde{D}.$$ 
    Consequently, we have $-Q \cdot Noise_t=1$.
    The proof of third constraint (\ref{max}) is given as follows
    \begin{align*}
q_{h,0} noise_{h,0}+ q_{h,1} noise_{h,1} &= -\frac{\binom{n}{h}}{\tilde{D}} colour_h ( (noise_{h,0})^2 \delta(t \bmod 2,\, h \bmod 2)\\
&+ (noise_{h,1})^2 \delta(t \bmod 2,\,(h+1)\bmod 2) )\\
&=-\frac{\binom{n}{h}}{\tilde{D}}colour_h \left( \delta(t \bmod 2,\, h \bmod 2) + \delta(t \bmod 2,\,(h+1)\bmod 2)\right) \\[1ex]
&=-\frac{\binom{n}{h}}{\tilde{D}} colour_h
\end{align*}
Since, the normalization factor $\tilde{D}$ and $colour_h$ are nonnegative, we have 
$$q_{h,0}\,\mathrm{noise}_{h,0}
+q_{h,1}\,\mathrm{noise}_{h,1} \leq 0.$$
The optimal value of the LP (\ref{max}) using definition (\ref{q_def}) is given is
\begin{align*}
    Q \cdot N_t &= \sum_{h=0}^{t-1} q_{h,0} + \sum_{h=t}^{n} q_{h,1}
\end{align*}
Since, $q_{t-1,0}=q_{t,1}=0$
\begin{align*}
    &Q\cdot N_t
    =\sum_{h=0}^{t-2} q_{h,0} +  \sum_{h=t+1}^{n} q_{h,1}\\
    &=\frac{1}{\tilde{D}}
\left(red_t \sum_{h=0}^{t-2}\delta(t \bmod 2, h \bmod 2)\binom{n}{h}+ yellow_t\sum_{h=t+1}^{n}\delta(t \bmod 2,(h+1)\bmod 2)\binom{n}{h}
\right)
\end{align*}
Using the Pascal's identity $\binom{n}{h}=\binom{n-1}{h-1}+\binom{n-1}{h}$, we get 
$$\sum_{h=0}^{t-2}\delta(t \bmod 2, h \bmod 2)\binom{n}{h}=\sum_{h=0}^{t-2}\binom{n-1}{h}$$
and the same combinatorial splitting applies to the yellow sum, resulting in the following identity
$$\sum_{h=t+1}^{n}\delta(t \bmod 2,(h+1)\bmod 2)\binom{n}{h}=\sum_{h=t}^{n-1}\binom{n-1}{h}.$$
Thus,
\begin{align*}
    Q \cdot N_t&=
\frac{1}{\tilde{D}}
\left(red_t \sum_{h=0}^{t-2}\binom{n-1}{h}+ yellow_t\sum_{h=t}^{n-1}\binom{n-1}{h}
\right)
\end{align*}
We consider the values of $red_t$ and $yellow_t$ case wise as follows.
\begin{enumerate}
    \item Let $s_{n-t} \leq n-1$, then $red_t=1-\frac{s_{n-t}}{n-1}$ and $blue_t=yellow_t=\frac{s_{t-1}}{n-1}$. We established the following identity in Lemma~\ref{dual_const1}
    $$\frac{s_{t-1}}{n-1}\binom{n-1}{t-1}=\left( 1- \frac{s_{n-t}}{n-1}\right) \sum_{h=0}^{t-2}\binom{n-1}{h}+\frac{s_{t-1}}{n-1} \sum_{h=t}^{n-1}\binom{n-1}{h}$$
    Thus,
    $$Q \cdot N_t =\frac{s_{t-1}}{\tilde{D}(n-1)}\binom{n-1}{t-1}=\frac{blue_t}{\tilde{D}}\binom{n-1}{t-1}$$
    \item Let $s_{n-t} > n-1$, then $red_t=0,$ $blue_t=\frac{s_{n-t}}{n-1}$, and $yellow_t=1$. Thus,
    \begin{align*}
    Q \cdot N_t&=
\frac{1}{\tilde{D}}
\left(red_t \sum_{h=0}^{t-2}\binom{n-1}{h}+ yellow_t\sum_{h=t}^{n-1}\binom{n-1}{h}
\right)\\
&=\frac{1}{\tilde{D}}\sum_{h=t}^{n-1}\binom{n-1}{h}
\end{align*}
  Using (\ref{eq7}), we get
  \begin{align*}
      Q \cdot N_t &=\frac{s_{n-t}}{\tilde{D}(n-1)}\binom{n-1}{t-1}=\frac{blue_t}{\tilde{D}}\binom{n-1}{t-1}.
  \end{align*}
  \item Let $t=\frac{n}{2}$ where $n$ is even then
  $$ red_t= yellow_{t+1},\quad 
        blue_t=blue_{t+1}, \quad
        yellow_t=red_{t+1}.$$
    The proof of the optimal value of (\ref{max}) follows depending on whether $s_{n/2+1} \leq n-1$ or $s_{n/2+1} > n-1$ as shown previously.
    $$Q \cdot N_t=\frac{blue_{n/2+1}}{\tilde{D}}\binom{n-1}{t-1}$$
\end{enumerate}
This completes our proof of the dual linear program (\ref{max}).

\section{Explicit Example of Protocol \texorpdfstring{\hyperref[prot1]{$\mathcal{P}_1$}}{P1}}\label{appC}
\begin{figure}[t]
    \centering
\includegraphics[width=0.7\linewidth]{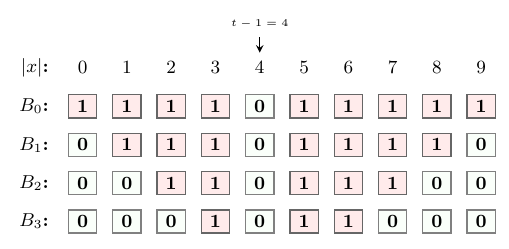}
    \caption{Bandwidth boxes for $n=10$, $t=5$ and $0 \leq k \leq 3$. The $0$ and $1$ entries represent the output parity $a_{|x|}$ of the bandwidth boxes.}
    \label{bandwidth_10}
\end{figure}
Let us consider a $10$-partite distribution of a \textsf{THRESHOLD} box for threshold $t=5$. WLOG, the players are grouped in size $(9,1)$ such that group of $9$ players have access to at most $9$-partite symmetric \textsf{XOR} \textsf{NLB}s.  Since $t=n/2=5$, the optimal protocol of \textsf{MAJORITY} function for even $n$ has a reflection symmetry with the optimal protocol of threshold $t={n}/{2}+1=6$. We have $s_{n-t}=s_{n-t-1}=s_4=65/7 = 9.2 > 9$, thus $\mu_{5}=\mu_{6}=10-6-1=3$. The players will use the following $\mu_5+3=6$ strategies as presented in the optimal protocol \hyperref[prot1]{$\mathcal{P}_1$}.
\begin{enumerate}
    \item The combined strategy of the players are represented as $T_0$ and $T_1$ with probabilities $q_0=\frac{390}{979}$ and $q_1=\frac{325}{979}$
    $$T_0=\bordermatrix{
    & 0 & 1\cr
    0&1    &     0\cr
    1&1&         0\cr
    2&1 &        0\cr
    3&1 &       0\cr
    4&1 &        0\cr
    5&0.5 &   0.5\cr
    6&     0 &   1\cr
     7 &   0 &   1\cr
     8 &   0 &   1\cr
     9 &   0 &   1\cr
     10&    0 &   1} \quad \quad T_1=\bordermatrix{
     & 0 & 1 \cr
   0 & 1  &       0\cr
   1 & 1  &       0\cr
   2 & 1  &       0\cr
   3 & 1  &       0\cr
   4 & 0.4&  0.6\cr
   5 & 0  &  1\cr
   6 & 0  &  1\cr
   7 & 0  &  1\cr
   8 & 0  &  1\cr
   9 & 0  &  1\cr
   10 & 0  &  1
         }
         $$
    \item There will be $4$ bandwidth boxes used by group A for all  $0 \leq k \leq 3$ where the remaining player outputs its input. Figure~\ref{bandwidth_10} represents the structure of the bandwidth boxes.  The following matrices $B_{0}$, $B_{1}$, $B_{2}$ and $B_{3}$  represent the combined strategies of the players.     $$B_{0}=\begin{pmatrix}
        0 &   1\\
    0.1   & 0.9\\
    0.2  &  0.8\\
    0.3 &  0.7\\
    1    &     0\\
         0 &   1\\
    0.6  &  0.4\\
    0.7  &  0.3\\
    0.8  &  0.2\\
    0.9  &  0.1\\
    1    &     0
    \end{pmatrix}, \quad B_{1}=\begin{pmatrix}
         1 &   0\\
    0   & 1\\
    0.2  &  0.8\\
    0.3 &  0.7\\
    1    &     0\\
         0 &   1\\
    0.6  &  0.4\\
    0.7  &  0.3\\
    0.8  &  0.2\\
    1  &  0\\
    0    &     1
    \end{pmatrix}, \quad B_{2}=\begin{pmatrix}
    1    &  0\\
    0.9  &  0.1\\
    0    &  1\\
    0.3  &  0.7\\
    1    &  0\\
    0    &  1\\
    0.6  &  0.4\\
    0.7  &  0.3\\
    1    &  0\\
    0.1  &  0.9\\
    0    &  1
    \end{pmatrix}, \quad B_{3}=\begin{pmatrix}
    1    &  0\\
    0.9  &  0.1\\
    0.8    & 0.2\\
    0  &  1\\
    1    &  0\\
    0    &  1\\
    0.6  &  0.4\\
    1  &  0\\
    0.2    &  0.8\\
    0.1  &  0.9\\
    0    &  1
    \end{pmatrix},$$
    with corresponding probabilities $p_{_0}=\frac{195}{979},$ $p_{_1}=\frac{14}{979},$ $p_{_2}=\frac{21}{979},$ and $p_{_3}=\frac{34}{979}$.
\end{enumerate} 
The probability distribution satisfies the normalization constraint.
$$q_0+q_1+p_0+p_1+p_2+p_3=\frac{390+325+195+14+21+34}{979}=1.$$
Plugging in the entries of the perfect $10$-partite \textsf{THRESHOLD} box $N_5$ and the matrices $\{T_0, T_1, B_0, B_1, B_2,B_3\}$ and the probability distribution into the constraint of the primal LP (\ref{min}) gives us the optimal bounded error $\epsilon=\frac{195}{979}.$

Since, $t=n/2=5$, the dual matrix of \textsf{MAJORITY} function has a reflection symmetry with the dual matrix of threshold $t={n}/{2}+1$. The dual matrix is defined colour wise as follows.
\begin{align*}
    red_5&=yellow_6=1\\
    yellow_5&=red_6=0\\
    blue_5&=blue_6=\frac{s_{\mu_6+1}}{n-1}=\frac{s_{4}}{9}=\frac{65}{63}\\
    \tilde{D}&=\sum_{i=0}^3 \binom{10}{i} + \frac{65}{63}\left(\binom{10}{4}+\binom{10}{5}\right)=\frac{1958}{3}
\end{align*}
Thus, the dual matrix is given as follows.
$$Q=\frac{3}{1958} \bordermatrix{
& 0 & 1 \cr
0 & 0 & -1\cr
1 & 10 & 0 \cr
2 & 0 & -45\cr
3 & 120 & 0 \cr
4 & 0 & -650/3\cr
5 & -260 & 0 \cr
6 & 0 & 0 \cr
7 & 0 & 0 \cr
8 & 0 & 0 \cr
9 & 0 & 0 \cr
10 & 0 & 0 
}$$
The optimal value is $Q \cdot N_5=\frac{3*130}{1958}=\frac{195}{979}$.
\section{Asymptotic Symmetry of Simulation Error \texorpdfstring{$\epsilon$}{epsilon}}\label{error_Symm}
 The highest error is expected to be achieved at \textsf{MAJORITY} function when $t=\frac{n}{2}$ however the graph of simulation error for a fixed number of players $n=1000$ as $t$ varies from $n/2$ to $n$ shows that the maximum error is attained at $t=(2-\sqrt{2})n \approx \frac{7n}{12}$. We describe the asymptotic behavior of the bounded error $\epsilon(t)$ in the limit of $n$ in the following theorem.
 \begin{theorem}\label{thm_asymp}
 Let $\epsilon_n(t)$ be the bounded error of protocol~\hyperref[prot1]{$\mathcal{P}_1$}.
Let $t=t(n)=xn$ then as $n\to\infty$
$$\epsilon_n(t) \to 
\begin{cases}
\dfrac{x(1-x)}{2-x}, & x\in(1/2,\,2/3),\\[2mm]
\dfrac{1-x}{4-3x}, & x\in[2/3,\,1],
\end{cases}$$
uniformly on subsets of each interval. Moreover:
\begin{enumerate}
  \item $\epsilon_n(n/2)\to \tfrac16$ and $\epsilon_n(2n/3)\to \tfrac16$;
  \item $\epsilon_n(7n/12)\to \tfrac{35}{204}\approx 0.17157$, and the limiting
        maximum is $3-2\sqrt2\approx 0.17157$, attained at $x=2-\sqrt2$;
  \item $\epsilon_n(n)\to 0$.
\end{enumerate}
 \end{theorem}
 \begin{proofof}{Theorem~\ref{thm_asymp}}
The simulation error is given as 
 \begin{equation*}\label{eq_epsilon}
     \epsilon(t)=\frac{s_{\mu_t}+n-1}{(1+\alpha_t+\gamma_t)(s_{\mu_t}+n-1)+s_{\mu_t}}
 \end{equation*}
 thus, we define $y(t)$ as
 \begin{align}
     y(t)&=\frac{1}{\epsilon(t)}=\frac{(1+\alpha_t+\gamma_t)(s_{\mu_t}+n-1)+s_{\mu_t}}{s_{\mu_t}+n-1}, \nonumber \\
     &=(1+\alpha_t+\gamma_t)+\frac{s_{\mu_t}}{s_{\mu_t}+n-1}. \label{eq_y}
 \end{align}
 The breaking point of the range of threshold $t$ is $t=2n/3$ where the inequality $s_{n-t}>n-1$ switches to $s_{n-t}\leq n-1$. Consequently, we consider two intervals of $x$ for the analysis of the limiting behavior of the bounded error; $(1/2,2/3)$ and $[2/3,1]$. We consider the case $t=n/2$ separately as it has a reflection symmetry with the threshold $t=n/2+1$
 \begin{enumerate}
\item Let $t=\frac{n}{2}$ and $x=\frac{1}{2}$ then $\alpha_t=2$  and
\begin{enumerate}
    \item Consider $s_{n-t-1} > n-1$ then $\mu_{n/2}=\mu_{n/2+1}=n/2-2$ and $\gamma_t=\frac{n}{n/2+1}=\frac{2n}{n+2}$. Thus, the equation (\ref{eq_y}) becomes
    \begin{align*}
       y(n/2)&=3+\frac{2n}{n+2}+\frac{s_{n/2-2}}{s_{n/2-2}+n-1}\\
        &=4+\frac{2n}{n+2} -\frac{1}{2^{n-1}}\binom{n-1}{n/2-1} 
    \end{align*}
    Taking the asymptotic limit of $y$ as $n \to \infty$ gives us $\lim_{n \to \infty } y(n/2)=6$ and the corresponding error is $\epsilon(n/2)=\frac{1}{6}.$
    \item Consider $s_{n-t-1}=s_{n/2-1} \leq n-1$ then $\mu_{n/2}=\mu_{n/2+1}=n/2+1-2=n/2-1$ and $\gamma_t=\frac{s_{n/2-1}}{s_{n/2-1}+n-1}+1$. Thus, the equation (\ref{eq_y}) becomes
    \begin{align*}
        y(n/2)&=4+2\frac{s_{n/2-1}}{s_{n/2-1}+n-1}\\
        &=4+2 \left(1-\frac{1}{2^{n-2}}\binom{n-1}{n/2-1} \right)\\
        &=6-\frac{2}{2^{n-2}}\binom{n-1}{n/2-1}
    \end{align*}
    As $n \to \infty$, the term $\binom{n-1}{n/2-1} \to 0$, thus, $\lim_{n \to \infty} y(n/2)=6$ and the error approaches $\lim_{n \to \infty}\epsilon(n/2)=1/6.$ We show that $\lim_{n \to \infty}\epsilon(2n/3)=1/6$ in the interval $t \in [2n/3, n]$ in part $(c)$.
\end{enumerate}
 \item \textbf{Global Maximum:}
 Let us consider the interval $\frac{n}{2} < t < \frac{2n}{3}$ and $x \in (1/2,2/3)$ where $\mu_t=n-t-1$, the variables $\gamma_t$ and $\alpha_t$ are give as
 $$\gamma_t=\frac{n}{n-t+1}, \quad \text{and } \quad \alpha_t=\frac{n}{t}$$
 and 
 $$s_{\mu_t}=s_{\mu_{n-t-1}}=\frac{n-1}{\binom{n-1}{n-t-1}}\sum_{k=0}^{n-t-2}\binom{n-1}{k}.$$
 Let us define $S=\sum_{k=0}^{n-t-2}\binom{n-1}{k}$ and $B=\binom{n-1}{t}=\binom{n-1}{n-t-1}.$ Now the equation (\ref{eq_y}) becomes 
 \begin{equation}\label{eq_y1}
     y(t)=1+\frac{n}{t}+\frac{n}{n-t+1}+\frac{S}{S+B}.
 \end{equation}
 The asymptotic behavior of $y(t)$ as $n \to \infty$ is given by
 \begin{align}
         \lim_{n \to \infty } \frac{n}{t}&=\lim_{n \to \infty } \frac{n}{nx}=\frac{1}{x} \nonumber \\
         \lim_{n \to \infty } \frac{n}{n-t+1}&=\lim_{n \to \infty } \frac{n}{n-nx+1}=\frac{1}{1-x} \label{gamma}
     \end{align}
The summation in $S$ is adjacent to the boundary coordinate $B$. The ratio of successive terms in the tail of the binomial distribution can be approximated as a geometric series with common ration $r$ where
$$r=\frac{\binom{n-1}{n-t-2}}{\binom{n-1}{n-t-1}}=\frac{n-t-1}{t+1}= \frac{n-nx-1}{nx+1}.$$
and as $n \to \infty$, $r \to \frac{1-x}{x}.$ Since $x > 0.5 $, we have $r<1$, the sum of geometric progression is
$$\sum_{i=1}^\infty r^i=\frac{S}{B}=\frac{r}{1-r}=\frac{1-x}{2x-1}$$
thus, $\frac{S}{S+B}=\frac{1}{x}-1$ and the asymptotic reciprocal of the simulation error (\ref{eq_y1}) as $n \to \infty$ is now dependent on the normalized threshold $x$ as 
\begin{equation*}
    y(x)=\frac{1}{1-x}+\frac{2}{x}.
\end{equation*}
Let us find the global minimum of the reciprocal function $y(x)
$ as follows
\begin{align*}
    y'(x)=\frac{1}{(1-x)^2}-\frac{2}{x^2}
\end{align*}
and letting $y'(x)=0$ gives us $x=2-\sqrt{2} \approx 7/12$. Let $t^* \in \left\{ \left\lfloor\frac{7n}{12} \right\rfloor, \left\lceil \frac{7n}{12} \right\rceil \right\}$ and the maximum error is achieved at threshold $t_{\max}$ given as 
$$t_{\max}=arg\{\max_{t^*} \epsilon(t^*)\}.$$
then the corresponding error is $$\epsilon(t)=\frac{1}{y(t)}\approx \frac{1}{y(7n/12)} \approx \frac{35}{204} \approx 0.1716$$
\item Lastly, let us consider the threshold $\frac{2n}{3} \leq t \leq  n$, then $s_{n-t} \leq n-1,$ $\gamma_t=\frac{n}{n-t+1}$, $\mu_t=t-2$ and $\alpha_t=\frac{s_{n-t}}{s_{t-2}+n-1}+1.$
\begin{equation}\label{y3}
    y(t)=2+\frac{n}{n-t+1}+\frac{s_{n-t}}{s_{t-2}+n-1}+\frac{s_{t-2}}{s_{t-2}+n-1}
\end{equation}
Now the threshold $t$ is defined as $t=xn$ where $x \in \left[\frac{2}{3},1 \right]$ then $n-t=(1-x)n \leq \frac{n}{3}$ and the asymptotic growth is given as 
\begin{align*}
    \lim_{n \to \infty }\frac{s_{n-t}}{s_{t-2}+n-1}&= 0\\
    \lim_{n \to \infty }\frac{s_{t-2}}{s_{t-2}+n-1}&=\lim_{n \to \infty }\frac{1}{1+\frac{n-1}{s_{t-2}}}=1 
\end{align*}
Plugging these asymptotic limits and equation (\ref{gamma}) in (\ref{y3}) gives
\begin{equation*}
    y(x)=3+\frac{1}{1-x}
\end{equation*}
which increases monotonically for $x \in [2/3,1]$ implying that the error $\epsilon(t) = \frac{1}{y(t)}$ decreases monotonically. Error is maximum  at $t=\frac{2n}{3}$ such that $y(2n/3)=6$ and $\epsilon(2n/3)=1/6$. It is interesting to note that the minimum error for thresholds $t=n/2$ and $t=2n/3$ match in the asymptotic limit of $n$. As $x \to 1^-$, $lim_{x \to 1^-} y(x)= \infty$ and $\epsilon_n (n) =\frac{1}{y(x)} \to 0.$
 \end{enumerate}
\end{proofof}
\end{document}